\documentclass{article}
\usepackage[margin=1in]{geometry}

\usepackage{natbib}
\setcitestyle{numbers,square}

\usepackage{amsmath}
\usepackage{amsthm}
\usepackage{amssymb}
\usepackage{xfrac}
\usepackage[hidelinks]{hyperref}
\usepackage{algorithm}
\usepackage{algpseudocode}

\newtheorem{proposition}{Proposition}
\newtheorem{lemma}{Lemma}
\newtheorem{corollary}{Corollary}

\theoremstyle{definition}
\newtheorem{definition}{Definition}

\newtheorem{example}{Example}

\theoremstyle{remark}
\newtheorem{remark}{Remark}

\usepackage{tikz}
\usetikzlibrary{arrows.meta}

\usepackage{microtype}
\usepackage[dvipsnames]{xcolor}
\usepackage{enumitem}
\usepackage{cleveref}

\newcommand{\PAV}{\mathrm{PAV}}
\newcommand{\HE}{\mathrm{HE}}
\newcommand{\EJR}{\mathrm{EJR}}
\newcommand{\FJR}{\mathrm{FJR}}
\newcommand{\en}{\mathrm{en}}

\title{Two Paths to Core+}
\author{Matthew M. Casey}
\date{}

\begin{document}

\maketitle

In this research note we give an intuitive explanation behind the definition of the recently proposed Core+ axiom. We begin with the established EJR+ axiom and show how it can be interpreted through the language of payment systems. We then identify two key aspects of the Core that separate it from EJR: \emph{heterogeneous satisfaction levels} and \emph{payment caps}. By adding one of these properties to the definition of EJR+, we recover the recently defined axioms of Bounded PAV Improvement and FJR+, respectively. Adding both recovers the definition of Core+. In this way we trace ``two paths" from EJR+ to Core+, and unite a number of recent results in one framework. Furthermore, this framework elucidates the close connection between PAV score and satisfaction of Core, recovering the 2-approximation between Bounded PAV Improvement and Core, and the observation that they coincide on party-list profiles. We give a simple proof that the PAV rule satisfies Bounded PAV Improvement, and then explain how the rule needs to be modified to satisfy Core+, demonstrating that the harmonic entropy rule defined by \citet{becker2026existence} is the natural generalization of PAV to capped payment systems. Finally, we introduce FJR-Exact, a family of rules that is modeled on the EJR-Exact family of rules, but designed to satisfy FJR+. We show that the FJR-GJCR, FJR-MES and RBG rules defined by \citet{frank2026polynomial} and \citet{teh2026strengthening} are closely connected to this family.

\subsection*{Concurrent Work}
During the preparation of this manuscript,  \citet{becker2026existence} uploaded an updated version of their paper, which contains some ideas similar to the ones presented here; this includes framing EJR+ and PAV through the language of payment systems, and a simplified proof that the harmonic entropy satisfies Core+. Our work was done independently and concurrently, with the payment system perspective on EJR+, FJR+, Core+, and PAV having been developed prior to \citet{becker2026existence} sharing the initial version of their paper.

%%%%%%%%%%%%%%%%%%

\section{Preliminaries}\label{sec:prelim}
We use $N$ to denote the set of \emph{voters}, and $C$ to denote the set of \emph{candidates}, with $n = |N|$ and $m=|C|$ being the number of voters and candidates, respectively. Each voter $i\in N$ has an \emph{approval set} $A_i \subseteq C$, with the tuple $\mathcal{A} = (A_1, \hdots, A_n)$ containing all the voter approvals. We use an integer $k\leq m$ to denote the \emph{target size} of the committee. Together, the tuple $(N, C, \mathcal{A}, k)$ defines a {\em multiwinner approval election}. A \emph{committee} $W \subseteq C, |W| = k$, is a size-$k$ set of candidates. We use $N_c = \{i\in N \mid c\in A_i\}$ to denote the voters that approve candidate $c$. We let $s_i = |A_i \cap W|$ denote the satisfaction of a voter with respect to a committee $W$---the number of candidates they approve in $W$. Finally, we use $[k]$ to denote the set $\{1,\dots,k\}$.

% For now I don't use quota. Things are a bit more complicated, since Droop quota is technically defined with a quota function $q(x)$ which returns the quota for deserving $x$ candidates. It is not the same as $x*q(1)$.
%Many voting rules and axioms in the voting literature are parameterized by a \emph{quota} $q\in \mathbb{Q}$. Though this parameter can mean different things depending on the setting, in the context of proportionality it denotes the number of voters that collectively ``deserve" one candidate. The axioms we study have mostly been studied using the Hare quota, $\frac{n}{k}$, though the stronger Droop quota, $\lfloor \frac{n}{k+1}\rfloor + 1$,  and arbitrary quotas have also been studied~\cite{casey2026justified,becker2026minimal}. In the interest of generality, we keep axioms parameterized by $q$, referencing specific $q$ as needed.

Throughout the paper we will use the concept of a \emph{payment system} $P$, a collection $(p_{i,c})_{i\in N, c\in C}\bigcup (r_i)_{i\in N}$ of nonnegative {\em payments} $p_{i, c}$ and {\em remainders} $r_i$. We say that a payment system $P$ {\em supports} an outcome $W$ if it satisfies the following properties:
\begin{enumerate}
    \item Voters only pay for candidates they approve: $\sum_{c\in C\setminus A_i} p_{i,c} = 0,\, \forall i\in N$.
    \item Voters have one unit of money in total: $r_i + \sum_{c\in C} p_{i,c} = 1,\, \forall i\in N$.
    \item Losing candidates receive no payments: $\sum_{i\in N} p_{i,c} = 0,\, \forall c\in C\setminus W$.
\end{enumerate}

Our definition of payment system is minimal, only including requirements that make the payments and remainders reasonable. This form will be convenient, allowing us to define various axioms as  payment systems with some additional requirements.

The central focus of this paper is the Core axiom. This axiom captures a strong notion of stability and fairness in an election. It is based on the concept of proportionality, that $x$\% of the voters are entitled to $x$\% of the candidates in the winning committee. Then, intuitively, a committee $W$ satisfies Core if there is no group of voters that would prefer to leave the election and elect their own group of candidates (of size proportional to the group's size). We define the axiom formally below.

\begin{definition}[Core~\citep{aziz2017justified}]\label{def:core}
    Consider an election $E = (N, C, \mathcal{A}, k)$. A group of voters $S$, together with a set of candidates $T$, is a {\em core-deviating group} with respect to a committee $W$ if 
    \begin{enumerate}
        \item The group is large enough to proportionally deserve $T$: $|S| \geq |T|\cdot \frac{n}{k}$,
        \item All members of the group prefer $T$ to $W$: $|A_i \cap T| > |A_i\cap W|,\, \forall i\in S$.
    \end{enumerate}
    A committee $W$ satisfies {\em Core} for $E$ if there is no core-deviating group with respect to $W$.
\end{definition}

%EE move below to conclusions?
\begin{remark}
\Cref{def:core} uses the quantity $\frac{n}{k}$, known as the {\em Hare quota}, to calculate the proportional entitlement of a group. However, the definition can be adapted to use other quotas. Of particular interest in prior work is the {\em Droop quota}, with corresponds to replacing the first constraint in \Cref{def:core} with $|S| > |T|\cdot \frac{n}{k+1}$. This is the smallest quota that can plausibly be satisfied on all elections: Even changing the $>$ sign to the $\ge$ sign can result in $k+1$ disjoint deviating groups, which cannot all be satisfied using only $k$ candidates. \citet{casey2026justified} showed that most results in the literature that hold for the Hare quota extend to the Droop quota. In particular, they show that since deviating groups must be of integer size, it suffices to replace the strict inequality and quota $\frac{n}{k+1}$ with a non-strict inequality and quota $\frac{kn+1}{k(k+1)}$:
indeed, for any integer $s$ and any $t\in [k]$ we have 
$s>t\cdot \frac{n}{k+1}$
if and only if $s\ge t\cdot \frac{kn+1}{k(k+1)}$. This modification is convenient, as strict inequalities are harder to work with. However, this equivalence does not hold for the new axioms we explore in this paper, as they are formulated in terms of fractional group sizes. Therefore for these axioms it is more appropriate to use the original version of the Droop axiom, i.e., a strict inequality and a quota $\frac{n}{k+1}$. Nevertheless, almost all axioms, results, and proofs in this paper apply to the Droop quota. For clarity of exposition, we will only explicitly discuss the Hare quota, except to clarify when a result would require the rounded version of the Droop quota from \citet{casey2026justified}.
\end{remark}

Another widely studied axiom is Extended Justified Representation (EJR), which is a weakening of Core. In particular, it additionally requires that for a deviating group $(S,T)$, all voters in $S$ approve all candidates in $T$. While the definition can be written identically to Core but with this additional constraint, an equivalent formulation will be more useful for us. We can recover the definition that is structurally similar to Core by setting $T$ to be any $\ell$ candidates jointly approved by the voters in $S$.
\begin{definition}[EJR~\citep{aziz2017justified}]\label{def:ejr}
    Consider an election $E = (N, C, \mathcal{A}, k)$ and $\ell\in [k]$. A group of voters $S$ is an {\em EJR-deviating group at level $\ell$} with respect to a committee $W$ if
    \begin{enumerate}
        \item The group is large enough to proportionally deserve $\ell$ candidates: $|S| \geq \ell\cdot \frac{n}{k}$.
        \item All members of the group have satisfaction less than $\ell$: $|A_i\cap W| < \ell ,\, \forall i\in S$.
        \item \label{item:ejr_joint} The group jointly approves $\ell$ candidates: $\left| \bigcap_{i\in S} A_i \right| \geq \ell,\, \forall i\in S$.
    \end{enumerate}
    A committee $W$ satisfies EJR for $E$ if there is no EJR-deviating group with respect to $W$ at any level $\ell\in [k]$.
\end{definition}
 Condition \ref{item:ejr_joint} forces deviating voters to be very cohesive in their preferences. This additional structure has made EJR much more tractable to understand, and various polynomial-time algorithms satisfying it are known.
Subsequently, \citet{brill2023robust} introduced a strengthening of EJR they dubbed EJR+. Their definition weakens the cohesiveness requirement for a deviating group, shifting the focus of cohesiveness to a single unselected candidate.
\begin{definition}[EJR+~\citep{brill2023robust}]
\label{def:ejr+}
    Consider an election $E = (N, C, \mathcal{A}, k)$ and $\ell\in [k]$. A group of voters $S$ is an {\em EJR+-deviating group at level $\ell$} with respect to a committee $W$ if
    \begin{enumerate}
        \item The group is large enough to proportionally deserve $\ell$ candidates: $|S| \geq \ell\cdot \frac{n}{k}$.
        \item All members of the group have satisfaction less than $\ell$: $|A_i\cap W| < \ell ,\, \forall i\in S$.
        \item \label{item:ejr+_joint} The group jointly approves an unselected candidate: $\exists c\in C\setminus W$ such that $c\in \bigcap_{i\in S} A_i$.
    \end{enumerate}
    A committee $W$ satisfies EJR+ for $E$ if there is no EJR+-deviating group with respect to $W$ at any level $\ell\in [k]$.
\end{definition}
It is easy to see that if a group is an EJR-deviating group then it is also an EJR+-deviating group. Indeed, the definitions differ in the third condition only. If an EJR-deviating group jointly approves $\ell$ candidates, but the satisfaction of every voter in the group is less than $\ell$, there must be some candidate that is approved by all group members, but is not in the committee. This candidate serves as the witness for condition \ref{item:ejr+_joint} of the EJR+ definition.

The concept of EJR+ has proven to be quite useful: A deviating group must agree on a single unelected candidate, which makes reasoning about such groups significantly easier. \citet{brill2023robust} show that EJR+ can be satisfied using a simple greedy algorithm; that checking whether a committee satisfies EJR+ can be done in polynomial time (checking for EJR is coNP-hard); and that an integer linear program can optimize a linear objective over EJR+ committees. This suggests that defining a Core+ analog to Core might similarly make it easier to reason about the Core, and to compute committees in the Core. \citet{becker2026existence} confirm this: they give a definition of Core+ and use it to design the first known algorithm satisfying Core. In what follows, we explain why their definition of Core+ is a natural analog of EJR+.

\section{Path 1}

\subsection{Reaching the Definitions}
\label{sec:path1_definitions}
We begin by asking: why is EJR+ a reasonable definition of fairness? The definition tells us that we should not allow EJR+-deviating groups, but what entitles such groups of voters to claim representation? Because the cohesiveness requirement on the voters is so weak, we cannot make a claim that the group could increase their satisfaction in any way by leaving the election.
To show why this group is deserving, we need to take a different perspective. Imagine a situation where we give each voter in the election money, and then they pool their money to purchase candidates to be included in the committee. In such a setting, it is natural to say that a group of voters would be upset if they could work together to reallocate their money and get a higher satisfaction (a similar guarantee to the one given by Core). However, it is also reasonable to say that a voter is willing to reallocate their money if it leaves them with the same satisfaction but more money remaining. Intuitively, voters have a preference to be efficient with their spending, and keep as much money as possible. A similar concept of deviation has been used by \citet{peters2021market} to define the stable priceability axiom and by \citet{haret2024committees} to define a weakly improving singleton deviation in a budgeting game. In both papers, voters deviate either by using their remaining money to purchase more candidates, or by transferring their payment from an old candidate to a new one so as to save money.

With this perspective in hand, we revisit EJR+-deviating groups. Consider an election $E$, a committee $W$, a group of voters $S\subseteq N$, and a level $\ell \in [k]$. We view the level $\ell$ as the target satisfaction for each member of the group $S$. The voters in $S$ may complain that they are unhappy with the outcome, so we must demonstrate to them why the outcome is reasonable for them. The burden of proof takes on a worst-case flavor: the voters are placated if we show that there exists a payment system under which they cannot deviate to gain satisfaction or save money. Though this may not be the most favorable payment system for these voters, it is a minimal requirement for the outcome to be reasonable. This leads to the following alternative definition of EJR+.
\begin{definition}(EJR+ via Payment Systems)
\label{def:ejr+_payment}
    Consider an election $E = (N, C, \mathcal{A}, k)$. Given a committee $W$, a payment system $P$ supporting $W$, 
    and a level $\ell\in [k]$, 
    consider the set of voters $S_{\ell} = \{i\in N \mid s_i < \ell\}$, and
    define the {\em deviating potential} of a voter $i\in S_\ell$ at level $\ell$ as 
    \[
        d_i(\ell) = \max \left(\frac{r_i}{\ell - s_i}, \max_{c' \in W} p_{i,c'}\right). 
    \]
    We say that $W$ satisfies EJR+ for $E$ if for each level $\ell \in [k]$ there exists a payment system $P$ supporting $W$ with the additional requirement that for each unselected candidate $c\in C\setminus W$ we have
    \[
        \delta_c(\ell) = \sum_{i\in S_{\ell} \cap N_c} d_i(\ell) < \frac{n}{k}.
    \]
    We refer to $\delta_c(\ell)$ as the {\em deviation power} of candidate $c$ at level $\ell$.
\end{definition}

There are a few things to unpack in this definition. First, the reader may be surprised that we allow a different payment system at each level, rather than a global payment system. While previous work has used payment systems as a justification of how a committee was purchased, we instead use them only as a counterfactual. That is, payment systems serve as certificates that the committee is at least somewhat reasonable for each group of voters. Thus we can use a different payment system to justify the committee to different groups. 

Second, the definition only considers $k$ groups of voters (one for each $\ell\in [k]$) rather than all groups of voters. This is because at a given level $\ell$ we only allow voters with satisfaction strictly below $\ell$ to deviate, and the 
%EE I am not sure I get the intuition here; what is deviation strengh?
deviation strength of the entire group $S_{\ell}$ is at least as strong as that of any other group $S \subset S_{\ell}$.

Finally, we justify our definition of voters' deviating potential. Recall that we wish to give the voter two ways to deviate. First, the voter can deviate to obtain higher satisfaction. In the case of EJR+, the voters have a target satisfaction $\ell$ that they aim for. Thus, we require that if they use their remaining money to purchase another candidate, they should split it equally among the $\ell - s_i$ candidates they need to reach the target. Alternatively, we allow the voters to deviate to save money. To reflect this, the deviating potential also allows a voter to retract their highest payment and use that money to purchase a new candidate instead.

Thus, the alternative definition of EJR+ (\Cref{def:ejr+_payment}) is `rationalized' via a payment system. 
Our proof of the equivalence comes from the fact that under the deviation-minimizing payment system for a given $\ell$ the  deviating potential of each voter in $S_\ell$ is $\frac{1}{\ell}$.

\begin{lemma}
\label{lem:ejr+_optimal}
    For a committee $W$ and level $\ell \in [k]$, the payment system that for each voter $i\in S_{\ell}$ satisfies $\frac{r_i}{\ell - s_i} = p_{i,c} = \frac{1}{\ell}$ for each $c\in W\cap A_i$ minimizes $d_i(\ell)$ and $\delta_c(\ell)$ for all voters $i\in S_\ell$ and candidates $c\in C\setminus W$ simultaneously.
\end{lemma}

\begin{proof}
    Consider a voter $i\in S_\ell$ and note that $s_i\le \ell-1$ and hence $\ell-s_i>0$. We claim that for any payment system it holds that $d_i(\ell) = \max \left(\frac{r_i}{\ell - s_i}, \max_{c' \in W} p_{i,c'}\right) \geq \frac{1}{\ell}$. Indeed, suppose that the second component of the outer $\max$, i.e., $\max_{c' \in W} p_{i,c'}$, is strictly smaller than $\frac{1}{\ell}$, and hence $p_{i, c'}<\frac{1}{\ell}$ for all $c'\in A_i\cap W$.
    Since $p_{i, c'}=0$ for each $c'\not\in A_i\cap W$, we obtain $r_i> 1- s_i\cdot\frac{1}{\ell}$ and hence $\frac{r_i}{\ell-s_i}>\frac{1}{\ell}$, i.e., the first component of the outer $\max$ is strictly greater than $\frac{1}{\ell}$. Accordingly, the only way to ensure that the deviating potential of $i$ is exactly $\frac{1}{\ell}$ is to set all payments $p_{i, c'}$ for $c'\in A_i\cap W$ to be exactly $\frac{1}{\ell}$, in which case $\frac{r_i}{\ell - s_i}=\frac{1}{\ell}$, too.

    Consequently, for the deviation power of each $c\in C\setminus W$ at level $\ell$ we have 
    \[
        \delta_c(\ell) = \sum_{i\in S_{\ell} \cap N_c} d_i(\ell) \ge |S_{\ell}\cap N_c|\cdot\frac{1}{\ell}, 
    \]
   and this lower bound is achieved exactly when 
   $\frac{r_i}{\ell - s_i} = p_{i,c} = \frac{1}{\ell}$ for each $i\in S_\ell$ and each $c\in W\cap A_i$.
\end{proof}

\begin{lemma}
\label{lem:ejr+_equivalence}
    Definitions \ref{def:ejr+} and \ref{def:ejr+_payment} are equivalent.
\end{lemma}

\begin{proof}
    Consider an election $E = (N, C, \mathcal{A}, k)$ and a committee $W$. 
    
    (\emph{$\neg$\ref{def:ejr+}$\implies$$\neg$\ref{def:ejr+_payment}}) Consider a group of agents $S$ that, together with a level $\ell$ and a jointly approved candidate $c\in C\setminus W$, witnesses a violation of \Cref{def:ejr+}.  Note that $S\subseteq N_c$ by the choice of $c$, and $S\subseteq S_\ell$ by condition 2 of \Cref{def:ejr+}; thus, $S\subseteq S_\ell\cap N_c$.
    Let $P$ be the payment system from \Cref{lem:ejr+_optimal}. Then 
    \[
         \delta_c(\ell) = \sum_{i\in S_{\ell} \cap N_c} \max \left(\frac{r_i}{\ell - s_i}, \max_{c' \in W} p_{i,c'}\right) \geq \sum_{i \in S} \frac{1}{\ell} = |S| \cdot \frac{1}{\ell} \geq \frac{n}{k}.
    \]
    By \Cref{lem:ejr+_optimal}, this means that 
    $\delta_c(\ell)\ge \frac{n}{k}$ for every payment system supporting $W$ that satisfies \Cref{def:ejr+_payment} at level $\ell$. Hence, $W$ violates \Cref{def:ejr+_payment}.

    (\emph{$\neg$\ref{def:ejr+_payment}$\implies$$\neg$\ref{def:ejr+}}) Assume there is some level $\ell$ for which no payment system satisfies Definition \ref{def:ejr+_payment}, i.e., for every payment system there is some candidate $c\in C\setminus W$ with $\delta_c(\ell)\ge \frac{n}{k}$. 
    Let $c\in C\setminus W$ be a candidate with $\delta_c(\ell)\ge \frac{n}{k}$ under the payment system of \Cref{lem:ejr+_optimal}.
     We claim that the group $S = S_{\ell} \cap N_c$ witnesses a violation of Definition \ref{def:ejr+}. 
    Indeed, we have $|A_i\cap W|=s_i<\ell$ for each $i\in S_\ell$, and all voters in $S$ approve $c$. It remains to argue that $S$ is large enough, i.e., $|S|\geq \ell \cdot \frac{n}{k}$. But this follows 
    from the choice of $c$ and the fact that $d_i(\ell)= \frac{1}{\ell}$ for each $i\in S_\ell$: indeed,  we have $\delta_c(\ell) = \sum_{i\in S_{\ell} \cap N_c} \frac{1}{\ell} \geq \frac{n}{k}$, implying that $|S_{\ell} \cap N_c| \geq \ell \cdot \frac{n}{k}$. 
    Therefore, Definition \ref{def:ejr+} is violated.
\end{proof}

This formulation of the definition will now be easy to generalize towards a definition of Core+. A key difference between EJR and Core is that a core-deviating group may have \emph{heterogeneous satisfaction levels}: there is no common cap $s_i<\ell$ on the satisfaction of all voters in a deviating group, so that voters can deviate regardless of their satisfaction, as long as deviating improves it. To capture this, we can modify our definition of EJR+ by adding the ability for voters of heterogeneous satisfaction levels to deviate: Given a group of voters $S$ of size $x$, instead of having one level $\ell$ at which voters in $S$ deviate, we consider a vector of levels $(\ell_1, \ell_2, \hdots, \ell_x)$, one for each voter $i\in S$, and we calculate the voters' deviating potential accordingly. The definition then requires that there exist a payment system for each such level vector and group $S$ such that no candidate collects $\frac{n}{k}$ in deviating potentials from $S$. 

In fact, we can implement this idea without explicitly considering all coalitions of agents and vectors of levels. To this end, note that each voter $i$ maximizes its deviating potential by setting its target representation to $s_i + 1$. Furthermore, when all deviators are required to have a shared level, adding voters to a deviating group can be harmful: highly satisfied voters would increase the level, thereby decreasing everyone's deviating potentials. However, with personalized levels, there is never any downside to adding more voters to the deviation.
Thus the group $S=N$, together with the vector of levels $(s_1 +1, s_2 + 1, \dots, s_n +1)$, is the hardest to satisfy: If some payment system $P$ satisfies the definition for $N$ and this vector of levels, then $P$ satisfies the definition for all $S\subseteq N$ and all  vectors of levels for $S$. We thereby obtain the following definition.

\begin{definition}(Bounded PAV Improvement (BPI) via Payment Systems)
\label{def:bounded_pav_payment}
    Consider an election $E = (N, C, \mathcal{A}, k)$. Given a committee $W$ and a payment system $P$ supporting $W$, define the {\em BPI deviating potential} of voter $i\in N$ as 
    \[
        d_i = \max \left(r_i, \max_{c' \in W} p_{i,c'}\right).
    \]
    We say that $W$
    satisfies {\em Bounded PAV Improvement (BPI)} if there exists a payment system $P$ supporting $W$ with the additional requirement that for each unselected candidate $c\in C\setminus W$ her {\em BPI deviation power} $\delta_c$ satisfies
    \[
        \delta_c = \sum_{i\in N_c} d_i < \frac{n}{k}.
    \]
\end{definition}

We refer to this axiom as Bounded PAV Improvement, as it coincides with the axiom of the same name formulated recently by \citet{golz2026approval}. We give their definition below. 

\begin{definition}[Bounded PAV Improvement (BPI)~\citep{golz2026approval}]
\label{def:bounded_pav}
Consider an election $E = (N, C, \mathcal{A}, k)$. A committee $W$ satisfies {\em Bounded PAV Improvement (BPI)} for $E$ if for every unselected candidate $c\in C\setminus W$ we have
\[
    \sum_{i\in N_c} \frac{1}{s_i + 1} < \frac{n}{k}.
\]
\end{definition}

The equivalence of these definitions follows by the same reasoning as the equivalence of the two EJR+ definitions. Specifically, given a committee $W$, we say that a payment system supporting $W$ is {\em uniform} if for each $i\in N$ with $A_i\cap W\neq\emptyset$ and each $c\in W\cap A_i$ we have 
$r_i = p_{i,c} = \frac{1}{s_i+1}$.
Analogously to \Cref{lem:ejr+_optimal}, we can show that the payment system minimizing BPI deviation potentials for all voters is the uniform payment system. The equivalence proof then follows similarly to \Cref{lem:ejr+_equivalence}. Since the proofs are so similar, we omit them for brevity.

\begin{lemma}
\label{lem:bpi_optimal}
    For a committee $W$, the uniform payment system  minimizes $d_i$ and $\delta_c$ for all voters $i\in N$ and candidates $c\in C\setminus W$ simultaneously.
\end{lemma}

\begin{lemma}
    Definitions \ref{def:bounded_pav_payment} and \ref{def:bounded_pav} are equivalent.
\end{lemma}

While this definition brings us closer to a definition implying Core, it still falls short. Consider the following example, which illustrates a situation where BPI is satisfied but Core is not.
\begin{example}
    \label{ex:bounded-pav-core}
    Consider an election with $N = \{1,2\}$, candidates $C = \{a,b,c,d,e\}$, $k=3$, and the following approval sets:
    \[ A_1=\{a,b\},\qquad A_2=\{a,c\}.\]
    On this election, committee $W = \{a,d,e\}$ satisfies BPI: we have $s_1=s_2=\frac12$, and each of $b$ and $c$ is only approved by one voter, so $\delta_b=\delta_c=\frac12<\frac{2}{3}$. However, $W$ fails Core, because 
    $N$, together with the set of candidates $T = \{a, b, c\}$ is a core-deviating group: indeed, 
    $|N|\ge |T|\cdot\frac{2}{3}$, and each voter approves two candidates in $\{a, b, c\}$ and one in $W$.
\end{example}

In \Cref{ex:bounded-pav-core}, the problem is that the payment system used to justify the committee can lead to unnecessary overpayment. In particular, it allows each voter to pay $\frac{1}{2}$ for $a$ and keep a remainder of $\frac{1}{2}$. However, this means candidate $a$ receives a total payment of $1$ when it only needs a payment of $\frac{n}{k} = \frac{2}{3}$ to justify its spot on the committee. In contrast, 
the size requirement imposed by Core guarantees that the group is large enough to afford these candidates jointly, if they make their payments smartly and avoid overpaying for $a$. For example, each voter can pay $\frac{1}{3}$ for $a$ and $\frac{2}{3}$ for their other approved candidate. 

In other words, showing that a committee satisfies Core comes with a higher burden of proof that a committee is reasonable for each group of voters. In particular, a committee can no longer be justified by a wasteful payment system: each candidate on the committee can receive at most $\frac{n}{k}$ in payments. We refer to these additional constraints as \emph{payment caps}, and to payment systems satisfying these constraints as \emph{capped payment systems}. Adding this requirement to BPI yields the Core+ axiom introduced by \citet{becker2026existence}.

\begin{definition}[Core+~\citep{becker2026existence}]\label{def:coreplus}
    Consider an election $E = (N, C, \mathcal{A}, k)$. A committee $W$ satisfies {\em Core+} for $E$ if there exists a payment system $P$ supporting $W$ that satisfies the following two additional requirements:
    \[
        \sum_{i\in N_c} p_{i,c} \leq \frac{n}{k}, \, \forall c\in W \qquad \text{ and } \qquad \delta_c < \frac{n}{k},\, \forall c\in C\setminus W.
    \]
\end{definition}

Thus, the two components separating EJR+ and Core+ are heterogeneous satisfaction levels and payment caps.

Note that we can assume without loss of generality that a payment system supporting a Core+ outcome has $r_i \geq p_{i,c}$ for each voter $i\in N$ and each candidate $c\in C$. Indeed, if one of the payments $p_{i, c}$ is larger than a remainder $r_i$, we can equalize them by transferring $(p_{i, c}-r_i)/2$ from that payment to the remainder. The resulting payment system still satisfies all conditions of \Cref{def:coreplus}: $c$ receives less payment, so its payment cap is still respected, and the new remainder and payment towards $c$
are both smaller than $p_{i, c}$; 
thus, for each $c'\in C\setminus W$ it holds that $\delta_{c'}$ does not increase. We can apply this transformation as long as some payments exceed the remainder; at the end, we reach a valid Core+ certificate with $r_i\ge p_{i, c}$
for all $i\in N$ and all $c\in C\setminus W$. 
This allows us to simplify the additional constraint on the payment system: we replace each 
$d_i = \max (r_i, \max_{c' \in W} p_{i,c'})$ with $r_i$, so that each $\delta_c=\sum_{i\in N_c}d_i$ becomes
$\delta_c=\sum_{i\in N_c}r_i$.

\begin{lemma}
\label{lem:core+_wlog}
    Consider an election $E = (N, C, \mathcal{A}, k)$. A committee $W$ satisfies {\em Core+}
    if and only if there exists a payment system $P$ that supports $W$ and satisfies (1) $\sum_{i\in N_c} p_{i,c} \leq \frac{n}{k}$ for all $c\in W$, (2) $r_i \geq p_{i,c}$ for all $i\in N, c\in C$, and (3) $\sum_{i\in N_c} r_i < \frac{n}{k}$ for all $c\in C\setminus W$.
\end{lemma}

We are now ready to show that Core+ is a strengthening of the Core.

\begin{lemma}
If a committee $W$ satisfies Core+ then it satisfies Core.    
\end{lemma}

\begin{proof}
    Let $W$ be a committee satisfying Core+ for an election $E = (N, C, \mathcal{A}, k)$, and let $P$ be a payment system witnessing this which satisfies $r_i \geq p_{i,c}$ for all $i\in N$, $c\in W$. Suppose, for the sake of contradiction, that there exists a core-deviating group $(S, T)$. Let $T_W = T\cap W$, $T_{\overline{W}}=T\setminus W$. 
    Consider a voter $i\in N$. Since $|A_i \cap T| > s_i = |A_i\cap W|$, it follows that $|A_i\cap T_{\overline{W}}|  = |A_i \cap (T\setminus W)|  \geq |A_i \cap (W\setminus T)| + 1$. Using this and the payment system constraints, for each voter $i\in S$ we have
    \[
        1 = \sum_{c\in W} p_{i,c} + r_i = \sum_{c\in T_W} p_{i,c} + \sum_{c\in W\setminus T} p_{i,c} + r_i \leq \sum_{c\in T_W} p_{i,c} + \sum_{c\in A_i \cap (W\setminus T)} r_i + r_i \leq \sum_{c\in T_W} p_{i,c} + |A_i \cap T_{\overline{W}}|\cdot r_i.
    \]
    Summing over all voters in $S$ and applying the payment cap and deviation constraints, we get
    \begin{align*}
        |S| \leq \sum_{i\in S} \sum_{c\in T_W} p_{i,c} + \sum_{i\in S}|A_i \cap T_{\overline{W}}|\cdot r_i \leq \sum_{c\in T_W}\sum_{i\in S} p_{i,c} + \sum_{c\in T_{\overline{W}}}\sum_{i\in S\cap N_c} r_i < |T_W|\cdot \frac{n}{k} + |T_{\overline{W}}|\cdot \frac{n}{k}  = |T|\cdot \frac{n}{k}.
    \end{align*}
    But, since $(S,T)$ is a core-deviating group we have $|S| \geq |T| \cdot \frac{n}{k}$, a contradiction.
\end{proof}

\subsection{Connections between Bounded PAV Improvement and Core(+)}\label{sec:connections_bpi_core}
Consider again \Cref{ex:bounded-pav-core}. If $a$ were not in the committee, then $a$ would witness a BPI violation. In fact, we can make a more general statement: every core-deviating group has \emph{some} candidate that would witness a BPI violation.

\begin{lemma}
    \label{lem:core-one-cand}
    Consider an election $E = (N, C, \mathcal{A}, k)$. 
    If $(S,T)$ is a core-deviating group for  a committee $W$, then there exists a $c\in T$ such that
    \[
        \sum_{i\in S\cap N_c} \frac{1}{s_i +1} \geq \frac{n}{k}.
    \]
\end{lemma}

\begin{proof}
    Since $(S, T)$ is a core-deviating group,
    we have $|S| \geq |T|\cdot \frac{n}{k}$ and
    $|A_i\cap T| \geq s_i + 1$ for each $i\in S$. Therefore,
    \begin{align*}
        \sum_{c\in T}\sum_{i\in S\cap N_c} \frac{1}{s_i + 1} = \sum_{i\in S}\sum_{A_i \cap T} \frac{1}{s_i + 1} \geq \sum_{i\in S} \frac{|A_i\cap T|}{|A_i\cap T|} = |S|\ge |T|\cdot \frac{n}{k}.
    \end{align*}
    Hence, there exists some candidate $c\in T$ such that $\sum_{i\in S\cap N_c} \frac{1}{s_i + 1} \geq \frac{n}{k}$.
\end{proof}

Suppose $W$ is not in the core, and consider a candidate $c$ whose existence is established in \Cref{lem:core-one-cand}.
The reason why $c$
need not be a witness of BPI violation is that it may be contained in the winning committee $W$;
indeed, this is the case for candidate $a$ in \Cref{ex:bounded-pav-core}. 
%Thus, \Cref{lem:core-one-cand} tells us that the only situation preventing BPI from implying Core is when the strongest candidates (as measured by $\sum_{i\in S\cap N_c}\frac{1}{s_i+1}$) that witness a Core violation are already in the committee. 
Thus, BPI implies core stability when this situation---the candidate in $T$ with the highest deviation potential is, in fact, in $W$---can be ruled out.
In particular, if $W$ satisfies BPI,  there are no core-deviating groups $(S,T)$ with $T\cap W = \emptyset$.

This observation explains the result of \citet{brill2024approval} that BPI implies Core in the party approval setting---a generalization of the party-list restricted domain. In that setting, each candidate has an infinite number of clones in the election. Thus, if a committee $W$ is not in the core, as witnessed by a core-deviating group $(S, T)$, all candidates in $T\cap W$ could be replaced by their clones 
 that are not in the committee. The resulting set $T'$ satisfies $T'\cap W=\emptyset$ and the group $(S, T')$ remains core-deviating, so by \Cref{lem:core-one-cand} there is a candidate $c\in T'$ witnessing that $W$ violates BPI.

Similarly, \Cref{lem:core-one-cand} explains the result of \citet{peters2020proportionality} that BPI provides a 2-approximation to Core, where the approximation factor is with respect to the utility gained from deviating. Formally, a committee $W$ satisfies 2-approximate Core if for every set of voters $S$ and a subset of candidates $T$ with $|S|\ge |T|\cdot\frac{k}{n}$ some voter in $S$ cannot increase their utility by more than a factor of 2 when deviating to $T$, 
i.e., $|A_i \cap T| \leq 2\cdot|A_i \cap W|$ for some $i\in S$. 
To see why BPI implies 2-approximate Core, suppose that $W$ is not in the 2-approximate Core, so there is a set of voters $S$ and a subset of candidates $T$ with $|S|\ge |T|\cdot\frac{k}{n}$ such that $|A_i \cap T| \geq 2\cdot|A_i \cap W|+1$ for all $i\in S$.
We can then lower-bound the number of unelected candidates in $T$ approved by voters in $S$: for each $i\in S$ we have
\[
|A_i\cap (T\setminus W)| \geq |A_i \cap T| - |A_i \cap W| \geq 2\cdot|A_i \cap W| + 1 - |A_i \cap W| = |A_i \cap W| +1.
\]
Let $T'=T\setminus W$.
The calculation above shows that $(S, T')$ is a core-deviating group with respect to $W$, and $T'\cap W=\emptyset$. \Cref{lem:core-one-cand} now implies that $W$ violates BPI.

Furthermore, \citet{golz2026approval} extend both of these results to an axiom they call frugal Lindahl priceability, which is equivalent to Core+. They show that BPI coincides with frugal Lindahl priceability in the party approval setting. They also show that BPI satisfies 2-frugal Lindahl priceability, their definition of a two approximation. We can also define a 2 approximation of Core+, which differs from their definition.\footnote{2-Core+ is strictly stronger than 2-frugal Lindahl priceability} 
\begin{definition}[2-Core+]
    Consider an election $E = (N, C, \mathcal{A}, k)$. A committee $W$ satisfies {\em 2-Core+} for $E$ if there exists a payment system $P$ supporting $W$ that satisfies the following two additional requirements:
    \[
        \sum_{i\in N_c} p_{i,c} \leq \frac{n}{k}, \, \forall c\in W \qquad \text{ and } \qquad \sum_{i\in N_c} d_i(2 s_i + 1)  < \frac{n}{k},\, \forall c\in C\setminus W.
    \]
\end{definition}
Unlike in Core+ where a voter has target satisfaction $s_i+1$ in their deviation potential, 2-Core+ requires each voter to target a level that more than doubles their satisfaction. This exactly mirrors the distinction between Core and 2-Core. In fact, the results from earlier can be extended further---BPI implies 2-Core+.

\begin{proposition}
    If a committee $W$ satisfies BPI then it satisfies 2-Core+.
\end{proposition}

\begin{proof}
    To show that $W$ satisfies 2-Core+ we construct a payment system as a witness. In this payment system, $p_{i,c}=0$ for all voters $i$ and candidates $c$ and each voter has remainder $r_i=1$. This payment system supports $W$ and respects payment caps.
    Then, by definition the 2-Core+ deviation potential of each voter is $d_i(2s_i+1) = \max \left(\frac{r_i}{2s_i + 1 - s_i}, \max_{c' \in W} p_{i,c'}\right) = \frac{1}{s_i+1}$, since all payments are 0. Since $W$ satisfies BPI we know that for each outside candidate $c\in C\setminus W$, $\sum_{i\in N_c} \frac{1}{s_i+1} < \frac{n}{k}$. Therefore for the payment system we constructed we have that $\sum_{i\in N_c} d_i(2s_i +1) < \frac{n}{k}$, so the payment system witnesses that $W$ satisfies 2-Core+.
\end{proof}

\subsection{Recovering the Harmonic Entropy Rule of \texorpdfstring{\citet{becker2026existence}}{Becker et al.}}
In this section, we use the framework developed so far to justify the Harmonic Entropy rule of \citet{becker2026existence}, which is the first rule in the literature to satisfy Core; in fact, it also satisfies Core+. We start by presenting its precursor: the PAV rule, which satisfies EJR+ \cite{aziz2017justified,brill2023robust}

\subsubsection{The PAV Rule}
The namesake for the Bounded PAV Improvement axiom is the Proportional Approval Voting (PAV) rule. This rule is based on an optimization problem that is closely related to selecting a committee that  maximizes the Nash welfare. 

We define the {\em PAV score} of a committee $W$ as $\PAV(W) = \sum_{i\in N} \sum_{j=1}^{s_i} \frac{1}{j}$. In words, each voter is assumed to have marginal value of $\frac{1}{j}$ for getting a $j$-th candidate they approve onto the committee. We can rewrite the score as $\PAV(W) = \sum_{i\in N} H(s_i)$ where $H(n)$ is the $n$-th harmonic number.
Then the PAV rule outputs $\arg \max_{W \subseteq C, |W| = k} \PAV(W)$: all size-$k$ committees that maximize the PAV score. 

The BPI axiom (Definition~\ref{def:bounded_pav}) can be interpreted as saying that adding a candidate $c\in C\setminus W$ to a committee $W$ increases the PAV score of $W$ by less than $\frac{n}{k}$: indeed, the marginal utility of a voter $i\in N_c$ from adding $c$ is exactly $\frac{1}{s_i+1}$. We can use this interpretation to prove that PAV satisfies BPI. Specifically, it suffices to show that, once we add a candidate $c^+\in C\setminus W$ to $W$, the resulting size-$(k+1)$ committee contains a candidate $c^-$ whose removal would reduce the total PAV score by at most $\frac{n}{k+1}$
(this follows by a simple averaging, argument, which we give below). Then, if $W$ violates BPI, as witnessed by some $c^+\in C\setminus W$, the committee $W\cup\{c^+\}\setminus\{c^-\}$ has a higher PAV score than $W$, a contradiction. We note that this is exactly the argument that was used by \citet{aziz2017justified} to show that PAV satisfies EJR. \citet{aziz2018complexity} put forward a quantitative version of this argument, to obtain a polynomial-time  algorithm for finding EJR committees that is based on local search;
in what follows, we adapt their proof to strengthen this result to BPI.

\begin{proposition}
    \label{lem:add-to-swap}
    Consider an election $E = (N, C, \mathcal{A}, k)$, a committee $W$ and a candidate $c^+\in C\setminus W$, and let  
    $q = \PAV(W\cup\{c^+\})- \PAV(W)$ be the increase in the PAV score of $W$ from adding $c^+$.
    Then there exists a candidate $c^-\in W$ such
    that for the committee $W^+= W\cup\{c^+\}\setminus\{c^-\}$ obtained from $W$ by swapping $c^+$ and $c^-$ we have $\PAV(W^+)\ge \PAV(W)+\frac{(k+1)q -n}{k}$.
    In particular, if $c^+$ witnesses that $W$ violates BPI, then $\PAV(W^+)\ge \PAV(W)+ \frac{n}{k^2}$.
\end{proposition}

\begin{proof}
    We begin by analyzing the committee $W' = W\cup \{c^+\}$ resulting from adding $c^+$ to $W$. By assumption, adding $c^+$ increases the PAV score by $q$.
    Then, for each $c\in W'$ we calculate $\Delta_{c} = \PAV(W') - \PAV(W' \setminus \{c\})$:
    the marginal decrease in PAV score when we remove some candidate $c$ from $W'$. Let $s'_i=|A_i \cap W'|$. Removing a candidate approved by a voter $i$ with $s'_i>0$ reduces $i$'s contribution to the PAV score by $\frac{1}{s'_i}$;
    summing over all candidates in $W'$ that $i$ approves (i.e., over $A_i\cap W'$), we obtain $s'_i\cdot\frac{1}{s'_i}=1$. Hence, 
    \[
        \sum_{c\in W'} \Delta_{c} = \sum_{c\in W'} \sum_{i\in N_c}\frac{1}{s'_i} = \sum_{i\in N: s'_i>0}\,\,\,\sum_{c \in A_i \cap W'} \frac{1}{s'_i} \leq n.
    \]
     Note that $\Delta_{c^+}=q$: removing $c^+$ from $W'$ is exactly the opposite of adding it to $W$. Thus $\sum_{c \in W} \Delta_{c} \leq n -q$. By an averaging argument, there exists some candidate $c^-\in W$ such that removing it decreases the score by at most $\frac{n - q}{k}$.
    Thus 
    $$
    \PAV(W\cup\{c^+\} \setminus \{c^-\})-\PAV(W)\ge q - \frac{n - q}{k} = \frac{(k+1)q - n}{k}.
    $$
    A violation of BPI implies $q\geq\frac{n}{k}$, so the change in score after the swap is at least $\frac{n}{k^2}$. 
\end{proof}

\Cref{lem:add-to-swap} shows that any committee whose PAV score cannot be increased by $\frac{n}{k^2}$ through a single candidate swap must satisfy BPI. PAV does not admit any such swaps since it chooses the committee that maximizes the PAV score, so in particular it satisfies BPI.

\citet{aziz2018complexity} proved an analogue of \Cref{lem:add-to-swap} for EJR. They then observed that one can start with an arbitrary committee, and makes single-candidate swaps that increase the PAV score by at least $\frac{n}{k^2}$ until no more such swaps exist. Since the PAV score of any committee is lower-bounded by 0 and upper-bounded by $n\cdot H(k)$, this local search procedure converges after at most $O(k^2 \ln k)$ swaps, and finding a profitable swap (if it exists) is easy, 
so this algorithm terminates in polynomial time; 
in contrast, computing the winning committee under PAV is NP-hard. \citet{aziz2018complexity}'s conclusion was that this algorithm, which they call $\frac{n}{k^2}$-local search PAV, satisfies EJR; \Cref{lem:add-to-swap} implies that is satisfies BPI.

To generalize this result to the Droop quota, we must be careful. \Cref{lem:add-to-swap} implies that PAV satisfies Droop-BPI: a violation of the axiom with any $q > \frac{n}{k+1}$ would yield a positive change in score under a candidate swap. However, to retain the polynomial-time guarantee of the local search algorithm we must use the rounded version of the Droop quota $\frac{kn+1}{k(k+1)}$ described in the preliminaries. Plugging $q = \frac{kn+1}{k(k+1)}$ into \Cref{lem:add-to-swap} tells us that $\frac{1}{k^2}$-local search PAV satisfies the axiom with that quota. This is sufficient to imply Droop-EJR+ since all violating groups in EJR+ must be of integer size. Thus, we recover the result of \citet{casey2026justified} that $\frac{1}{k^2}$-local search PAV satisfies Droop-EJR+.
Unfortunately, the only conclusion we can derive for Droop-BPI is that this axiom is satisfied by the variant of local search PAV that continues until no local improvement of any size exists. \citet{kraiczy2024lower} showed that this algorithm may take superpolynomial time to complete. Therefore, it remains an open question whether Droop-BPI can be satisfied in polynomial time.

Since we have seen the close connection between the PAV rule and BPI, and have shown Core+ to be equivalent to BPI with payment caps, a natural question is whether we can modify the PAV rule to satisfy Core+. To that end, we begin by restating the PAV rule as an optimization rule over payment systems. 
To do so, we need to assign an objective function value to each payment system.
Recall that, by \Cref{lem:bpi_optimal}, the uniform payment system minimizes the BPI deviation potential for all candidates simultaneously; it is natural to expect the optimal payment system for PAV to coincide with the one that is optimal for BPI. Motivated by these concerns, we restate PAV as follows.

\begin{lemma}\label{lem:pav-payment}
    PAV is the rule that maximizes the objective $\sum_{i\in N} H(\frac{1}{r_i} - 1)$ over all pairs $(W, P)$, where $W$ is a size-$k$ committee and $P$ is a payment system that supports $W$ and satisfies the additional constraint that $r_i \geq p_{i,c}$ for all $i\in N, c\in W$.\footnote{Since $\frac{1}{r_i} - 1$ may be non-integer, instead of $H$ we can use the Digamma function---the extension of $H$ to the reals. However, the PAV optimum always attains integer value for $\frac{1}{r_i} - 1$, so for our expository purposes it suffices to use $H$.}
\end{lemma}
\begin{proof}
    Fix a committee $W$. We claim that, among all payment systems that support $W$ and satisfy the constraint
    $r_i \geq p_{i,c}$ for all $i\in N, c\in W$, 
    the uniform payment system is optimal for our objective.
    Indeed, once we fix $W$ (and hence $s_i$ for all $i\in N$), 
    we can maximize the contribution of every voter $i$ independently. To do so, we aim to decrease $r_i$ as much as possible; as $r_i$ has to be at least as large as $s_i$ other terms, this is achieved at 
    $r_i = p_{i,c} = \frac{1}{s_i +1}$, i.e., for the uniform payment system.
    
    For this payment system, $H(\frac{1}{r_i} - 1)=H(s_i)$. 
    Thus, we recover the standard definition of PAV: our rule outputs a pair $(W, P)$, where $W$
    is a committee that maximizes the PAV score and $P$
    supports $W$ and satisfies $r_i \geq p_{i,c}$ for all $i\in N, c\in W$.
\end{proof}

Note that we could have instead defined the rule to use $\max (r_i, \max_{c\in W} p_{i,c})$ in the denominator of the objective and dropped the additional constraint on the payment system. However, as we saw in \Cref{lem:core+_wlog} for Core+, it is without loss of generality to only consider payment systems with $r_i \geq p_{i,c}$, and we do so for simplicity.

\subsubsection{Generalizing to the Harmonic Entropy Objective}
Given the alternative formulation of PAV offered by \Cref{lem:pav-payment}, let us re-examine \Cref{lem:add-to-swap} to see why PAV satisfies BPI. We identify two key components of that proof. First, when we add to the committee an outside candidate that can claim at least $\frac{n}{k}$ in deviation potentials, we increase the objective by at least $\frac{n}{k}$. Second, after such an addition, there is some candidate we can remove so as to decrease the objective by at most $\frac{n}{k+1}$. Our goal is to design an objective function for capped payment systems that mirrors this behavior.

Let us examine more closely what happens to the PAV objective when we add a candidate. Consider a voter $i$ who approves the candidate $c^+$ added to the committee. As we argued above, the PAV objective is maximized by the uniform payment system.  For convenience, we collect the remainders and positive payments of  voter $i$ in decreasing order in a vector of length $s_i+1$, which we call the \emph{payment vector}. Since we require that $r_i \geq p_{i,c}$, the remainder is always the first entry in this vector, so we denote the vector as $(r_i, \mathbf{p}_i)$. We say that a payment vector is {\em uniform} if all of its entries are equal. 
%We say that the payment vector $(x_0, \dots, x_m)$ is {\em uniform}
%if there is an index $t\in [m]$ such that $x_j=\frac{1}{t}$ for $j\le t$ and $x_j=0$ for $t<j\le m$. 

The uniform payment systems for $W$ and $W\cup\{c^+\}$ both assign voter $i$ a uniform payment vector: namely,  
$(\frac{1}{s_i+1}, \frac{1}{s_i+1}, \hdots, \frac{1}{s_i+1})$ for the former and  $(\frac{1}{s_i+2}, \frac{1}{s_i+2}, \hdots, \frac{1}{s_i+2})$ for the latter.
%$(\frac{1}{s_i+1}, \frac{1}{s_i+1}, \hdots, \frac{1}{s_i+1}, 0, \hdots, 0)$ for the former and  $(\frac{1}{s_i+2}, \frac{1}{s_i+2}, \hdots, \frac{1}{s_i+2}, 0, \hdots, 0)$ for the latter. 
Thus, adding $c^+$ changes the objective value by  
$$
H\left(1/{\frac{1}{s_i+2}} - 1\right) - H\left(1/{\frac{1}{s_i+1}} - 1\right) = H(s_i+1) - H(s_i) = \frac{1}{s_i+1} = r_i.
$$
Since $r_i$ is also the deviation potential of voter $i$, this connects an increase in PAV score from adding $c^+$ to the deviation
potential of $c^+$.

Conversely, when we remove a candidate $c^-$ from the committee, we can analyze the impact on the optimal payment system and the PAV objective.
Consider a voter $i\in N_{c^-}$ supporting $c^-$.
Voter $i$'s payment vector for the optimal payment system  changes from $(\frac{1}{s_i + 1}, \frac{1}{s_i + 1}, \hdots, \frac{1}{s_i + 1})$ to $(\frac{1}{s_i}, \frac{1}{s_i}, \hdots, \frac{1}{s_i})$. Accordingly, the difference in the objective value for these two payment systems is 
$$
H\left(1/{\frac{1}{s+1}} - 1\right) - H\left(1/{\frac{1}{s_i}} - 1\right) = H(s_i) - H(s_i-1) = \frac{1}{s_i} = r'_i.
$$
In fact, there is a useful symmetry here: the effect of removing $c^-$ from $W$ is the same as the effect of adding $c^-$ to $W\setminus \{c^-\}$. 

%We identify two things the PAV objective is doing. Firstly, because the objective is inversely proportional to the remainder, the optimal point always minimizes the remainder as much as possible. As a result, when a candidate is added to the committee, a little bit of money is taken from each element in the payment vector to construct the new payment. The amount removed is exactly enough so that all elements in the payment vector are equal after the redistribution. Symmetrically, when a candidate is removed, the payment that was allocated to them is distributed evenly across all other elements in the payment vector.
%Secondly, the change in the objective value when the candidate is added is exactly equal to the value of the remainder.

We notice three key properties of the PAV objective function that allow for the proof of \Cref{lem:add-to-swap} to go through. First, when a candidate is added or removed, the optimal payment system redistributes each voter's payment vector to make it uniform again. Second, voter $i$'s contribution to the PAV objective is $H(\frac{1}{r_i} - 1)$. Finally, adding a candidate $c^+$ increases the contribution of $i\in N_{c^+}$ to the PAV objective by $r_i$.

Now, we show how to generalize these key properties to an objective function over capped payment systems.
We first generalize the behavior of the payment system when a candidate is added to the committee. Due to constraints of payment caps, the payment vector for a voter may fail to be uniform. Thus, when adding a candidate, we make the payment vector as uniform as possible without increasing any entry. To this end, we use the operator $\Phi(\cdot)$ defined by \citet{becker2026existence}. Given a length-$\rho$ vector ${\mathbf x}\in \mathbb{R}^\rho_{+}$ whose entries sum to 1, we define
\[
    \Phi({\mathbf x}) = (\min(x_1, \delta), \min(x_2, \delta), \dots, \min(x_\rho, \delta), \delta)
\]
where $\delta\in \mathbb{R}$ is chosen so that the entries in the new vector sum to 1, $|| \Phi(x) ||_1 = 1$. Such a $\delta$ always exists and is unique.
% TODO: Should I give a brief proof of why this is?
%EE: it's obvious to me due to thinking about MES; not sure if it's obvious otherwise. One can add:
This is because the mapping $\delta\mapsto \delta+\sum_{i=1, \dots, \rho}\min(x_i, \delta)$ is a continuous piecewise linear function that is monotonically increasing
and maps $0$ to $0$ and $1$ to $z\ge 1$.
Note that $\Phi$ maps a uniform payment vector to another uniform payment vector, which has one more (positive)  entry.
 This recovers the behavior we observed in PAV.
For arbitrary payment vectors, $\Phi$ behaves similarly:
it picks a cutoff point, and equalizes all entries above that cutoff point and the new entry, while keeping the lower entries unchanged.
%setting the new entry equal to all entries whose value was greater than or equal to $\delta$. In other words, all entries in the vector are made equal except for those that are too small
(as setting those equal to the new entry would require increasing them).
It is important that none of the entries increase, as this means that the new payment vector continues to respect all payment cap constraints. Thus, in constructing the new payment vector, $\Phi$ is being as faithful as possible to PAV's behavior while ensuring that all payment cap constraints
are respected.

Now that we have an operator that describes how the payment system changes when a candidate is added, we design an objective function generalizing the other two key properties we identified. Let $F$ be the {\em score function}, mapping a voter's payment vector to a real number, so that the total score of a payment system is given by $\sum_{i\in N}F(r_i, {\mathbf p}_i)$.
Our first requirement is that $F$ coincides with the PAV objective in the special case where the payment vector is uniform. Thus for a uniform payment vector  of length $\rho$ we require
\begin{equation}
    \label{eq:obj_value_uniform}
    F\left(\frac{1}{\rho}, \dots, \frac{1}{\rho}\right)  = H(\rho-1).
\end{equation}

Our second requirement is that a voter's change in score when an approved candidate is added is equal to their remainder. We express this criterion through the equality 
\begin{equation}
    \label{eq:obj_change_under_addition}
    F(\Phi(r_i, \mathbf{p}_i)) - F(r_i, \mathbf{p}_i) = r_i.
\end{equation}
We saw that in the case of uniform payment vectors, it was sufficient to use $F(r_i, \mathbf{p}_i) = H(\frac{1}{r_i} - 1)$. However, with more general payment vectors, this objective no longer works, as it does not take into account the distribution of the other payments.
This is illustrated by the following example.
\begin{example}
Consider two payment vectors $(r_1, {\mathbf p}_1) = (\frac{1}{2}, \frac{1}{2})$ and $(r_2, {\mathbf p}_2) = (\frac{1}{2}, \frac{1}{4}, \frac{1}{4})$. Using $H(\frac{1}{r_i} - 1)$ as the objective function, we get a score of $H(1)$ for both vectors. Applying $\Phi$ to each, we get 
$$
(r'_1, {\mathbf p}'_1) = \Phi(r_1, {\mathbf p}_1) = \left(\frac{1}{3}, \frac{1}{3}, \frac{1}{3}\right), \qquad
(r'_2, {\mathbf p}'_2) = \Phi(r_2, {\mathbf p}_2) = \left(\frac{1}{4}, \frac{1}{4}, \frac{1}{4}, \frac14\right)
$$ 
For these payment vectors, we have 
$H(\frac{1}{r'_1} - 1)=H(2)$,   $H(\frac{1}{r'_2} - 1) = H(3)$. Then for $(r_1, {\mathbf p}_1)$ the difference is $H(2) - H(1) = \frac{1}{2}$, exactly satisfying \Cref{eq:obj_change_under_addition}. However, for $(r_2, {\mathbf p}_2)$ the difference is $H(3) - H(1) = 5/6 > 1/2$, violating \Cref{eq:obj_change_under_addition}. Indeed, since $H(\frac{1}{r_i} - 1)$ only depends on the remainder $r_i$, it cannot distinguish between $(r_1, {\mathbf p}_1)$ and $(r_2, {\mathbf p}_2)$, which respond differently to the addition of a new candidate. 
\end{example}

We now proceed to define a score function $F$ that takes the entire payment vector into account.
Together, requirements~\eqref{eq:obj_value_uniform} and~\eqref{eq:obj_change_under_addition} are almost sufficient to uniquely determine $F$. We add one additional requirement, namely, 
\begin{equation}\label{eq:obj_trailing}
F({\mathbf x},0) = F({\mathbf x}), 
\end{equation}
which says that adding a 0 payment does not change the objective value. This requirement is reasonable, as the PAV objective also ignores zero payments.

We will now argue that there is a unique objective function $F$ satisfying requirements~\eqref{eq:obj_value_uniform}--\eqref{eq:obj_trailing}. Indeed, by requirement~\eqref{eq:obj_value_uniform},  $F$ is uniquely defined on uniform payment vectors. We will now show that Requirement~\eqref{eq:obj_change_under_addition} can be used to extend it to all vectors 
${\mathbf x}\in \mathbb{R}^\rho_{+}$ such that $||{\mathbf x}||_1=1$.
Requirement~\eqref{eq:obj_trailing} then extends $F$ to vectors with trailing zeroes.

\begin{lemma}\label{lem:phi-to-uniform}
   For every vector ${\mathbf x}\in \mathbb{R}^\rho_{+}$ with  $||{\mathbf x}||_1=1$, there is a $t>0$ such that the vector ${\mathbf x}^{(t)} = \Phi^t({\mathbf x})$,
   obtained by $t$ successive applications of $\Phi$ to $\mathbf x$, is uniform.
\end{lemma}
\begin{proof}
 For each $t>0$, let $x_{\max}^t$ be the maximum entry of ${\mathbf x}^{(t)}$, and let $m^t$ be the number of entries in ${\mathbf x}^{(t)}$ that are equal to $x_{\max}^t$. Suppose that $\Phi$ adds an entry of value $\delta^{t+1}$ at iteration $t+1$. Then $\Phi$ replaces each $x_{\max}^t$ with $\delta^{t+1}$, so $x_{\max}^{t+1}=\delta^{t+1}$.
As $\Phi$ also creates an additional entry of size $\delta^{t+1}$, we have $m^{t+1}\ge m^t+1$. By induction, this implies that $m^t\ge t$ for all $t>0$.

On the other hand, by definition of $\Phi$, iteration $t+1$ does not change the entries of ${\mathbf x}^{(t)}$ that are smaller than $\delta^{t+1}$, and the vector becomes uniform as soon as 
$\delta^{t+1}$ is smaller or equal than the 
smallest entry of ${\mathbf x}^{(t)}$.

Now, let $x^*$ be the smallest entry of $\mathbf x$, and let $t^*=\lceil\frac{1}{x^*}\rceil$. We have argued that $m_{t^*}\ge t^*$;
since $||{\mathbf x}^{(t^*)}||_1=1$ and ${\mathbf x}^{(t^*)}$ contains $m^{t^*}$ entries of value $\delta^{t^*}$, it follows that $\delta^{t^*}\le 1/{t^*}\le x^*$. Hence, the vector becomes uniform at iteration $t^*$ or earlier.
\end{proof}

Given a vector ${\mathbf x}\in \mathbb{R}^\rho_{+}$, let $T$ be the smallest positive integer such that $\Phi^T({\mathbf x})$ is uniform;
by \Cref{lem:phi-to-uniform}, 
$T$ is well-defined.
\Cref{eq:obj_value_uniform} fixes the value of $F$ on ${\mathbf x}^{(T)}$: we have $F({\mathbf x}^{(T)}) = H(\rho+T-1)$. We can now apply \Cref{eq:obj_change_under_addition} to work backwards and find the exact value of $F({\mathbf x})$. Specifically, $F({\mathbf x}) = F(\mathbf{x}^{(1)}) - x_1 = F({\mathbf x}^{(2)}) - x^{(1)}_1 - x_1 = \dots$. Letting $x^{(0)}_1 = x_1$, we can write this succinctly as
\begin{equation*}
    F({\mathbf x}) = H(\rho+T-1) - \sum_{t = 0}^{T-1} x^{(t)}_1.
\end{equation*}

This is exactly the \emph{Harmonic Entropy} function defined by \citet{becker2026existence}. We then define the Harmonic Entropy objective of a committee $W$.

\begin{definition}[Harmonic Entropy Objective]
    Let $\hat{\mathcal{P}}(W)$ be the set of all capped payment systems for a committee $W$. Then the \emph{Harmonic Entropy} of a committee $W$ is
    \[
    \HE(W) = \max_{P \in \hat{\mathcal{P}}(W)} \HE(P), \quad \text{ where } \quad \HE(P) = \sum_{i\in N} F(r_i, {\mathbf p}_i).
    \]
\end{definition}
\citet{becker2026existence} define the Harmonic Entropy voting rule to return all size-$k$ committees that maximize the Harmonic Entropy objective. Observe that, in contrast, PAV returns all size-$k$ committees that maximize the Harmonic Entropy objective over uncapped payment systems. \citet{becker2026existence} prove that the Harmonic Entropy rule satisfies Core+. In fact, as we have shown, its underlying score function $F$ is the unique score function satisfying three requirements above, which capture our intuition about how to generalize PAV. In the following section we give an alternative proof that the rule satisfies Core+, mirroring the proof we gave that PAV satisfies BPI.

\subsubsection{The Harmonic Entropy Rule Satisfies Core+}
Now that we have constructed a rule which generalizes PAV to capped payment systems, we prove an analog of \Cref{lem:add-to-swap} connecting violations of Core+ with improvements in the Harmonic Entropy objective. The proof takes the same general approach by showing that if we have a Core+ violation we can add a candidate to the committee and increase the score by at least $\frac{n}{k}$, and then subsequently can remove a different candidate and reduce the score by at most $\frac{n}{k+1}$, leading to a positive change in score.

However, the proof is a little bit more involved due to the payment caps. Firstly, when we add a candidate $c$ to the committee that witnesses a violation of Core+, we can set the new payment system by applying $\Phi$ to $c$'s approvers. We showed earlier how the change in Harmonic Entropy will be equal to the deviating potential, so the score will increase by at least $\frac{n}{k}$. However, simply applying $\Phi$ could lead to a violation of $c$'s payment cap. Nevertheless, using the convexity of $\HE$ we argue that there exists a valid capped payment system that increases the score by at least $\frac{n}{k}$.

The argument concerning the removal of a candidate is also more complicated. We show how to distribute the payments of a removed candidate in a way that acts as the inverse of $\Phi$, similarly to how removal in PAV has the inverse effect on the payment system of addition. Because of the payment caps there may be multiple ways to invert $\Phi$, so we give one that is convenient to work with. Additionally, we no longer have the nice property that the sum of removal costs of all candidates is equal to $n$. Because of the payment cap constraints, there may be some candidates that when removed cannot have their payments distributed very equally, and most of the payment gets absorbed by the remainder. This can lead to a very large decrease in the Harmonic Entropy. However, we will show a weaker invariant: if $\Delta_c$ denotes the loss in Harmonic Entropy when $c$ is removed, then the sum over candidates of $\min (\Delta_c, \frac{n}{k})$ is at most $n$. This is enough to complete the proof in a similar manner to PAV.

Our proof requires the concavity of the Harmonic Entropy, and requires us to use an optimal payment system that has the nice property that a voter's payment towards a candidate is only smaller than $r_i$ if that candidate's payment cap is reached. Intuitively, such an optimal system always exists since if the candidate's cap is not reached we can increase the payment towards that candidate and decrease the remainder. This brings the vector closer to uniformity, which is preferred by the objective. For brevity, we omit the proofs of these conditions and refer the reader to \citet{becker2026existence}.

\begin{lemma}[\citep{becker2026existence}]
    \label{lem:he_concavity}
    The Harmonic Entropy function $F$ is concave.
\end{lemma}

\begin{lemma}[\citep{becker2026existence}]
\label{lem:core+_payments_nice}
    For any committee $W$, there always exists a capped payment system that attains the maximum $\HE(W)$ with the properties that 
    $r_i \geq p_{i,c}$ and a voter's payment towards an approved candidate is only less than the remainder if the cap for that candidate is reached: $p_{i,c} < r_i \implies \sum_{j\in N_c} p_{j,c} = \frac{n}{k}$.
\end{lemma}

\begin{proposition}
    If there is a candidate $c$ whose addition to $W$ would cause a Harmonic Entropy improvement of $q > \frac{n}{k+1}$, then there exists a candidate $c'\in W$ such that swapping $c'$ with $c$ increases the Harmonic Entropy score of the committee by $\frac{(k+1)q - n}{k}$. In particular, a candidate witnessing a violation of Core+ can be swapped into the committee and increase the Harmonic Entropy score by at least $\frac{n}{k^2}$. 
\end{proposition}

\begin{proof}
    Consider committees $W$, and a candidate $a$ that when added to the committee increases the score by at least $q$. Let $W' = W\cup \{a\}$ and $P$ be a payment system maximizing $\HE$ with the additional properties laid out in \Cref{lem:core+_payments_nice}.
    
    \emph{Removing a candidate.} We calculate the marginal loss $\Delta_{c} = \HE(W') - \HE(W)$ in the Harmonic Entropy score when we remove some candidate $c$ from $W'$. We focus only on removing candidates who received payments totaling strictly less than $\frac{n}{k}$. By our assumption on $P$, each voter $i\in N_{c}$ approving $c$ has $p_{i,c} = r_i$. 
    We construct a new payment system $P^{(-c)}$ by refunding the payments made to candidate $c$. For each $i\in N_c$ we do the following simultaneously:
    \begin{enumerate}
        \item Increase each entry in the payment vector at a rate of 1.
        \item When the total payments towards a candidate reach their cap, stop increasing those payments.
        \item When the total increase in a voter's payment vector equals $p_{i,c}$ stop the procedure for that voter.
    \end{enumerate}
    Since each voter's remainder has no cap, it can absorb as much excess as is needed, so the procedure always terminates.
    Note that for each voter, this procedure does not increase the payment to any candidate $b$ whose original payment was $p_{i,b} < r_i$. This is because, by assumption such candidates are all already at their cap, and so the procedure does not increase their payments. 
    Thus the procedure only increases the entries that started out equal to $r_i$. Furthermore the amount of money the procedure distributes to the other entries is exactly equal to $p_{i,c} = r_i$. Thus if we apply $\Phi$ to each voter in $P^{(-c)}$ we will get back $P$. $\Phi$ will equalize the payments as much as possible, back to the original $r_i$, while not modifying those entries that are below $r_i$. So our redistribution procedure acts as the inverse of $\Phi$.
    We can then bound the score change when $c$ is removed as
    \[
        \Delta_{c} \leq \sum_{i\in N_{c}} \left( F(r^{(-c)}_i, \mathbf{p}_i^{(-c)}) - F(r_i, \mathbf{p}_i) \right) = \sum_{i\in N_{c}} \left( F(r^{(-c)}_i, \mathbf{p}^{(-c)}_i) - F(\Phi(r^{(-c)}_i, \mathbf{p}^{(-c)}_i)) \right) = \sum_{i\in N_{c}} r^{(-c)}_i
    \]
    Where the last equality follows by \Cref{eq:obj_change_under_addition}. This value only upper bounds the score change, as the optimal payment system after $c$ is removed need not be the one described by our refund procedure. However, this will be enough to prove our claim.

    Next, we introduce an auxiliary redistribution procedure which will be useful for our proof. We follow the same procedure as above, but redistribute the remainder of each voter across their other payments. In this case it is possible for the procedure to terminate without redistributing the entire remainder, if all approved candidates reach their cap. That will not affect the rest of the proof. Let $r^*_i$ and $p^*_{i,c}$ be the remainder and payments resulting after this auxiliary redistribution. 
    For each candidate $c$ we define the sum of payments after the procedure as $P^*_{c} = \sum_{i\in N_{c}} p^*_{i,c}$. Since the redistribution stops contributing to each candidate when they reach their cap, we know that $P^*_{c} \leq \frac{n}{k}$. Furthermore since each voter has a budget of 1 we know that $\sum_{{c}\in W'} P^*_{c} \leq n$. By the pigeonhole principle this implies that at least one candidate has $P^*_{c} \leq \frac{n}{k+1} < \frac{n}{k}$.

    We now analyze only candidates that have $P^*_{c} < \frac{n}{k}$. For such candidates, it must be that all their approvers finished redistributing their entire remainder. If not, they could continue to increase their payment to $c$, contradicting the termination of the redistribution. Finally, we compare the auxiliary redistribution with the redistribution when we removed $c$. In both cases, for each $i\in N_{c}$ we redistributed the same amount, $r_i = p_{i,c}$, stopping only when the entirety had been redistributed. In the absence of other voters, these procedures, would function exactly the same, with the roles of $r_i$ and $p_{i,c}$ as distributor and receiver swapped. This would imply that $p^*_{i,c} = r^{(-c)}_i$.
    However, in the auxiliary procedure, we also redistribute remainders of nonapprovers of $c$. These other simultaneous redistributions can change how quickly other candidate's caps are reached, and thus can make $p^*_{i,c}$ differ from $r^{(-c)}_i$.

    We claim that the other voters can only cause $p^*_{i,c} \geq r^{(-c)}_i$. We let $t^*_i$ and $t^{(-c)}_i$ be the times at which the auxiliary and $c$-redistributions complete for voter $i$. By definition, $p^*_{i,c} = p_{i,c} +t^*_i$ and $r^{(-c)} = p_{i,c} + t^{(-c)}_i$. 
    We argue that $t^*_i\geq t^{(-c)}_i$. In particular, at any point in time, any target entry in the payment vector the auxiliary procedure is redistributing to must also be available for the $c$-procedure to redistribute to. 
    Indeed, if a candidate has not reached their cap yet in the auxiliary procedure, then it is not possible for that candidate to have reached their cap in the $c$-redistribution, as it has fewer voters redistributing. Therefore, at each time step, $c$ redistributes at least as much as the auxiliary procedure, and therefore terminates earlier or at the same time as the auxiliary procedure. This implies that $t^{(-c)}_i \leq t^*_i$ and thus that $p^*_{i,c} \geq r^{(-c)}_i$.

    Finally, this tells us that $\Delta_{c} \leq \sum_{i\in N_{c}} r^{(-c)}_i \leq \sum_{i\in N_{c}} p^*_{i,c} \leq P^*_{c}$ for candidates with $P^*_{c} < \frac{n}{k}$. For all other candidates we have $P^*_{c} = \frac{n}{k}$ by the candidate caps. Thus we conclude that
    \[
        \sum_{c\in W'}\min\left(\Delta_c, \frac{n}{k}\right) \leq \sum_{c\in W'} P^*_{c} \leq n.
    \]
    Removing the candidate $a$ we just added would decrease the score by at least $q$, so by the pigeonhole principle there must be some other candidate $c\in W$ with $\min (\delta_c, \frac{n}{k}) < \frac{n-q}{k}$. Then since $\frac{n}{k} > \frac{n-q}{k}$, we conclude that $\delta_c < \frac{n-q}{k}$. Thus $\HE(W\cup\{a\}\setminus{c}) - \HE(W)$ is at least $q - \frac{n-q}{k} = \frac{(k+1)q -n }{k}$.

    \emph{Adding a candidate violating Core+.} In the final step of the proof we argue that if a committee $W$ violates Core+ then we can add some outside candidate to it that increases the Harmonic Entropy score by at least $\frac{n}{k}$. Let $P$ be a payment system that maximizes $\HE(W)$ and has $r_i \geq p_{i,c}$ for all voters and candidates. Since $W$ violates Core+ there must be some $c\in C\setminus W$ that has a deviating potential of at least $\frac{n}{k}$. We use $R = \sum_{i\in N_c} r_i$ to denote the deviating potential of this candidate.
    We then add $c$ to the committee and apply $\Phi$ to each voter that approves $c$ to construct a payment system $P'$. 
    By \Cref{eq:obj_change_under_addition} we know that $\HE(P') \geq H(P) +\sum_{i\in N_c} r_i \geq H(P) + R$.
    The only problem is that $P'$ may not respect the cap of the newly added candidate. To solve this problem we construct a new payment system, $(1-\frac{q}{R}) P + \frac{q}{R}P'$. Then the newly added candidate receives at most $\frac{q}{R}\cdot R = q$ in payment, staying below its cap. By \ref{lem:he_concavity}, the Harmonic Entropy is concave and thus
    \[
        \HE((1-\frac{q}{R}) P + \frac{q}{R}P') \geq 1-\frac{q}{R} \HE(P) + \frac{q}{R}(H(P) +R) = H(P) + q.
    \]
    So we have constructed a valid payment system for $W\cup\{c\}$ that increases the Harmonic Entropy by at least $q$.
    
     Combining this with the removal argument we conclude that if a committee violates Core+, there exists a single candidate swap that increases the Harmonic Entropy by at least $\frac{n}{k^2}$. 
\end{proof}

The implications of this proposition mirror those of \Cref{lem:add-to-swap}. The Harmonic Entropy rule and its $\frac{n}{k^2}$-local search variant both satisfy Core+. For details on how to implement the bounded local search variant in polynomial time see \citet{becker2026existence}. 

Unlike with the PAV result, we cannot just plug in a different quota $q$ to this lemma and conclude that the rule satisfies Core+ with the quota. The problem is that the rule is optimizing over capped payment systems with cap $\frac{n}{k}$, so these payment systems cannot act as certificates for other quotas. To extend the result to satisfying Core+ with a different quota $x$ we need to change the definition of $\HE(W)$ to only optimize over payment systems satisfying that quota $x$. Then the removal proof changes to give $\sum_{c\in W'} \min(\delta_c, x) \leq n$. 
For the rounded version of the Droop quota ($\frac{kn+1}{k(k+1)}$) this yields that the $\frac{1}{k^2}$-local search Harmonic Entropy rule satisfies Core+ with the rounded version of the Droop quota. Since every Core violating group must be of integer size, this suffices to prove that the $\frac{1}{k^2}$-local search variant of the rule optimizing over Droop payment systems satisfies Droop-Core in polynomial time. As with BPI, it remains an open question whether Droop-Core+ can be satisfied in polynomial time.

The results in this section demonstrate that the Harmonic Entropy rule is exactly the analog of PAV for capped payment systems. We hope that this exposition has made that clear, and that it provides insights that can be applied in future work.

\section{Path 2}
\subsection{Reaching the Definitions}
In \Cref{sec:path1_definitions} we identified two key changes that needed to be made to EJR+ to reach Core+: heterogenous satisfaction levels, and caps on the payments candidates in the committee receive. In this section, we again start with EJR+, but first add payment caps, yielding FJR+, and then add heterogeneous levels, giving Core+ again. First, we add payment caps to \Cref{def:ejr+_payment}, while keeping the rest of the axiom the same.

\begin{definition}[FJR+ via Payment Systems]
\label{def:fjr+_payment}
    Consider an election $E = (N, C, \mathcal{A}, k)$. A committee $W$ satisfies FJR+ for $E$ if for each level $\ell \in [k]$ there exists a payment system $P$ supporting $W$ that satisfies the following two additional requirements,
    \[
        \sum_{i\in N_c} p_{i,c} \leq \frac{n}{k}, \, \forall c\in W \qquad \text{ and } \qquad \delta_c(\ell) < \frac{n}{k},\, \forall c\in C\setminus W.
    \]
\end{definition}

We refer to this axiom as FJR+ as it coincides with the definition of FJR+ proposed by \citet{teh2026strengthening}. The definition from that paper looks much more similar to \Cref{def:ejr+}, our initial definition of EJR+. We use the notation of \citet{becker2026existence} for the definition, as it simplifies the definition.

\begin{definition}[FJR+~\citep{teh2026strengthening}]
\label{def:fjr+}
    Consider an election $E = (N, C, \mathcal{A}, k)$. Given a committee $W$, a \emph{fractional deviating group at level $\ell$} consists of a voter participation vector $y \in \mathbb{R}^n_{\geq 0} \setminus \{\mathbf{0}\}$ and candidate quantity vector $z\in \mathbb{R}^{m}_{\geq 0}$ such that 
    \begin{enumerate}
        \item The group is large enough to proportionally deserve the candidates: $\sum_{i\in N} y_i \geq \frac{n}{k}\cdot \sum_{c\in C} z_c$.
        \item All members of the group have satisfaction less than $\ell$: $|A_i \cap W| < \ell$ for all $i \in N$ with $y_i >0$.
        \item $z$ provides each voter $\ell$ utility per unit of deviation: $\sum_{c\in A_i\setminus W} z_c + \sum_{c\in A_i \cap W} \min(y_i, z_c) \geq \ell y_i, \, \forall i\in N$.
    \end{enumerate}
\end{definition}

Throughout the paper we have described each axiom through two definitions: a payment system version and a deviating group version. These two types of definitions are actually dual to each other---a payment system certifies that no deviating group exists and vice versa. \citet{becker2026existence} use Farkas' lemma to prove that the payment system definition of Core+ we presented here is the LP dual of a definition based on fractional deviating groups. Their proof can be adapted to show an equivalence between \Cref{def:fjr+_payment,def:fjr+}.

\begin{lemma}
    \Cref{def:fjr+_payment,def:fjr+} are equivalent.
\end{lemma}

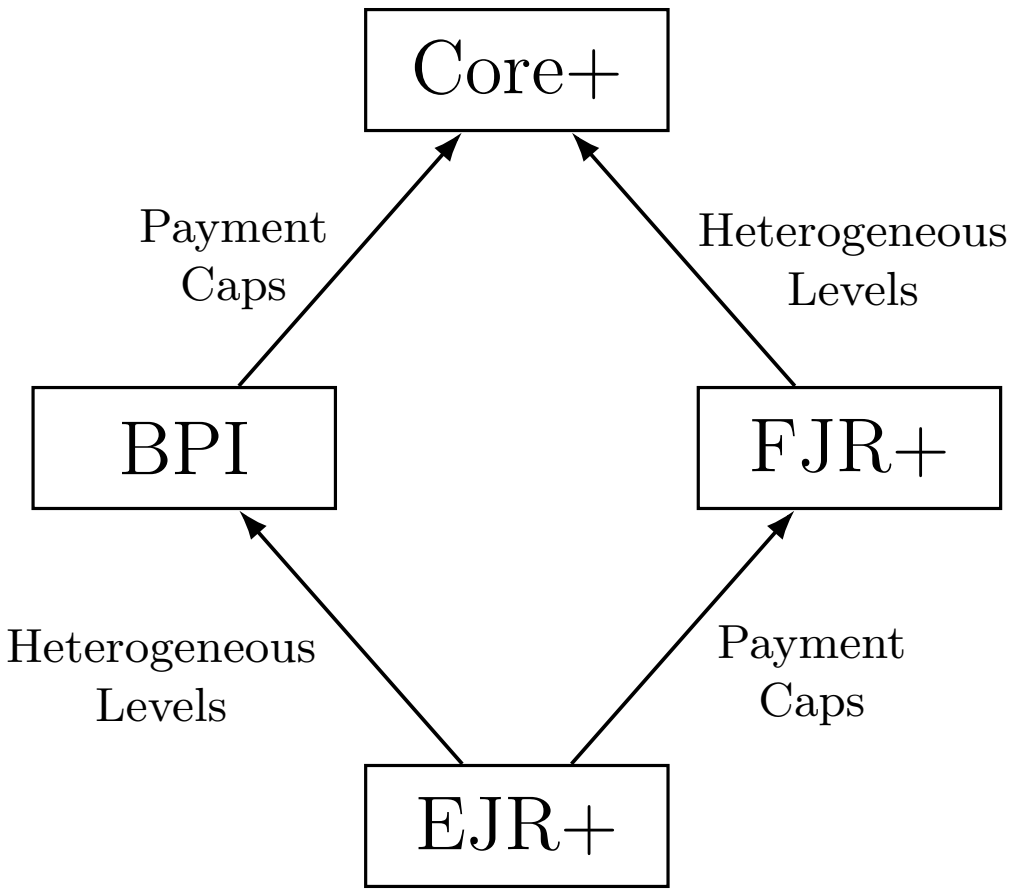
\begin{figure}
    \centering
    \begin{tikzpicture}[
        axiom/.style={
            draw,
            line width=0.6pt,
            minimum width=2cm,
            minimum height=0.8cm,
            inner sep=3pt,
            font=\Large,
            align=center
        },
        arrow/.style={
            -{Latex[length=2mm,width=1.4mm]},
            line width=0.7pt
        },
        edge label/.style={
            font=\small,
            align=center,
            inner sep=1pt
        }
    ]
    
        % Boxes
        \node[axiom] (ejr)  at ( 0,   0)   {EJR+};
        \node[axiom] (bpi)  at (-2.2, 2.5) {BPI};
        \node[axiom] (fjr)  at ( 2.2, 2.5) {FJR+};
        \node[axiom] (core) at ( 0,   5)   {Core+};
    
        % Lower-left arrow: EJR+ to BPI
        \draw[arrow] (ejr) --
            node[edge label, pos=0.35, left=4mm]
            {Heterogeneous\\Levels}
            (bpi);
    
        % Lower-right arrow: EJR+ to FJR+
        \draw[arrow] (ejr) --
            node[edge label, pos=0.35, right=4mm]
            {Payment\\Caps}
            (fjr);
    
        % Upper-left arrow: BPI to Core+
        \draw[arrow] (bpi) --
            node[edge label, midway, left=1mm]
            {Payment\\Caps}
            (core);
    
        % Upper-right arrow: FJR+ to Core+
        \draw[arrow] (fjr) --
            node[edge label, midway, right=0.5mm]
            {Heterogeneous\\Levels}
            (core);
    \end{tikzpicture}
    \caption{Connections between the four payment system based axioms in the paper. The left half corresponds to ``Path 1" and the right half to ``Path 2". The arrows and their labels indicate what additional criteria is added from one axiom to the next, e.g. adding heterogeneous levels to EJR+ yields BPI. Implications between axioms go in the opposite direction of the arrows.}
    \label{fig:paths}
\end{figure}

We can now add heterogeneous levels to the definition of FJR+ in the same way we did to EJR+ in \Cref{sec:path1_definitions}. Doing so recovers \Cref{def:coreplus}, the definition of Core+ and completes the second path from EJR+ to Core+. \Cref{fig:paths} shows the connections between the axioms.

%%%%%%%%%%%%%%%

\subsection{Connections between EJR+ and FJR(+)}

In \Cref{sec:connections_bpi_core} we showed close connections between BPI and Core/Core+. The proofs in that section relied on the fact that BPI and Core+ differ only in their inclusion of payment caps. Similarly, EJR+ and FJR+ also differ only in their inclusion of payment caps. In fact, we can derive all of the same equivalences from that section for these two axioms. We begin by giving the definition of FJR, an axiom that sits between EJR and Core, and which FJR+ is an extension of.

\begin{definition}[FJR~\citep{peters2021proportional}]\label{def:FJR}
    Consider an election $E = (N, C, \mathcal{A}, k)$. A group of voters $S$, together with a set of candidates $T$, is an {\em FJR-deviating group at level $\ell$} with respect to a committee $W$ if 
    \begin{enumerate}
        \item The group is large enough to proportionally deserve $T$: $|S| \geq |T|\cdot \frac{n}{k}$,
        \item All members of the group have satisfaction less than $\ell$: $|A_i \cap W| < \ell, \, \forall i\in S$.
        \item Each voter approves $\ell$ candidates in $T$: $|A_i \cap T| \geq \ell, \, \forall i \in S$.
    \end{enumerate}
    A committee $W$ satisfies {\em FJR} for $E$ if there is no FJR-deviating group with respect to $W$ at any level $\ell \in [k]$.
\end{definition}

Then we can prove a corresponding result to \Cref{lem:core-one-cand}, which tells us that there always exists some candidate in an FJR-deviating group that would witness an EJR+ violation.

\begin{lemma}
    Consider an election $E = (N,C, \mathcal{A}, k)$. If $(S,T)$ is an FJR-deviating group at level $\ell$ for a committee $W$, then there exists a $c\in T$ such that
    \[
        \sum_{S_{\ell} \cap N_c} \frac{1}{\ell} \geq \frac{n}{k}
    \]
\end{lemma} 

\begin{proof}
    Since $(S, T)$ is an FJR-deviating group at level $\ell$,
    we have $|S| \geq |T|\cdot \frac{n}{k}$ and
    $|A_i\cap T| \geq \ell$ for each $i\in S$. Furthermore, since $s_i < \ell$ for each voter in $S$, we know that $S \subseteq S_{\ell}$. Therefore,
    \begin{align*}
        \sum_{c\in T}\sum_{i\in S_{\ell}\cap N_c} \frac{1}{\ell} \geq \sum_{i\in S}\sum_{A_i \cap T} \frac{1}{\ell} \geq \sum_{i\in S} \frac{|A_i\cap T|}{\ell} \geq |S|\ge |T|\cdot \frac{n}{k}.
    \end{align*}
    Hence, there exists some candidate $c\in T$ such that $\sum_{i\in S_{\ell}\cap N_c} \frac{1}{\ell} \geq \frac{n}{k}$.
\end{proof}

As before, this lemma allows us to conclude that if $W$ satisfies EJR+, there are no FJR deviating groups $(S,T)$ with $T\cap W = \emptyset$, in other words using only outside candidates. As a corollary, we recover the results of \citet{golz2026approval} that EJR+ and FJR coincide in the party approval setting and that EJR+ provides a 2-approximation to FJR. The reason these results follow is identical to the reasoning given in \Cref{sec:connections_bpi_core}.

Just as with BPI/Core+, the above two connections can be extended to FJR+ as well. We begin by showing that EJR+ and FJR+ coincide in the party approval setting.
\begin{proposition}
    EJR+ and FJR+ coincide in the party approval setting.
\end{proposition}

\begin{proof}
    Since FJR+ implies EJR+, we need only to prove that in this setting EJR+ implies FJR+. Consider a party approval election $E = (N,C, \mathcal{A}, k)$ and committee $W$ that satisfies EJR+ for $E$. Then we claim that for each $\ell \in [k]$ the uniform payment system at level $\ell$ certifies that $W$ satisfies FJR+ at level $\ell$. Indeed by \Cref{lem:ejr+_optimal} this payment system minimizes the deviation power of each candidate simultaneously, and since the committee satisfies EJR+ this means that $\delta_c(\ell) < \frac{n}{k},$ $\forall c\in C\setminus W$. Therefore it remains only to show that the payment system satisfies the payment caps. For any $c\in W$, the sum of of payments towards $c$ is $\sum_{i\in N_c} p_{i,c} = \sum_{i\in N_c} \frac{1}{\ell}$. Now consider a candidate $c' \in C\setminus W$ that is a clone of $c$. Since $c'$ is a clone it has the same set of voters that approve it, and then by our above argument that deviation power is bounded for outside candidates we have
    \[
        \sum_{i\in N_c} \frac{1}{\ell} =
        \sum_{i\in N_{c'}} \frac{1}{\ell} = \sum_{i\in N_{c'}} d_i(\ell) = \delta_c(\ell) < \frac{n}{k}.
    \]
    Therefore for each candidate in the committee the uniform payment system at level $\ell$ obeys the candidate cap constraint. We conclude that $W$ satisfies FJR+.
\end{proof}

Finally, we can define a 2-approximation to FJR+ analogously to how we defined 2-Core+. In particular, when we consider voters with satisfaction level at most $\ell$ we require that they target a utility of $2\ell$ in their deviation payments. This again corresponds to how 2-FJR requires voters to reach more than twice as much utility from deviating as they all currently have. We conclude by showing that EJR+ implies 2-FJR+.

\begin{definition}[2-FJR+]
    Consider an election $E = (N, C, \mathcal{A}, k)$. A committee $W$ satisfies {\em 2-FJR+} for $E$ if for each level $\ell \in [k]$ there exists a payment system $P$ supporting $W$ that satisfies the following two additional requirements:
    \[
        \sum_{i\in N_c} p_{i,c} \leq \frac{n}{k}, \, \forall c\in W \qquad \text{ and } \qquad \sum_{i\in S_{\ell} \cap N_c} d_i(2\ell)  < \frac{n}{k},\, \forall c\in C\setminus W.
    \]
\end{definition}

\begin{proposition}
    If a committee $W$ satisfies EJR+ then it satisfies 2-FJR+.
\end{proposition}

\begin{proof}
    To show that $W$ satisfies 2-FJR+ we construct a payment system for each level $\ell$ as a witness. In fact we can use the same payment system for all levels. In this payment system, $p_{i,c}=0$ for all voters $i$ and candidates $c$ and each voter has remainder $r_i=1$. This payment system supports $W$ and respects payment caps.
    Then, by definition the 2-FJR+ deviation potential of each voter at level $\ell$ is $d_i(2\ell) = \max \left(\frac{r_i}{2\ell - s_i}, \max_{c' \in W} p_{i,c'}\right) < \frac{1}{\ell}$, since all payments are 0 and $s_i < \ell$. Since $W$ satisfies EJR+ we know that for each $\ell \in [k]$ and each outside candidate $c\in C\setminus W$, $\sum_{i\in S_{\ell} \cap N_c} \frac{1}{\ell} < \frac{n}{k}$. Therefore for each $\ell \in [k]$, the payment system we constructed yields $\sum_{i\in S_{\ell}\cap N_c} d_i(2\ell) < \frac{n}{k}$, so the payment system witnesses that $W$ satisfies 2-FJR+.
\end{proof}

\subsection{FJR-Exact}
In this section we introduce an iterative payment-based family of rules called FJR-Exact, a strict subset of the EJR-Exact family of rules defined by \citet{aziz2018complexity}. Subsequent work by \citet{sanchez2025note} proved that all EJR-Exact rules satisfy EJR+ and showed that both the GJCR and MES rules are members of the EJR-Exact family\footnote{Technically, GJCR has a different termination condition than EJR-Exact. See the text preceding our \Cref{prop:rbg_fjr_exact} for a similar discussion pertaining to RBG and FJR-Exact.}. We show analogous results, first showing that all FJR-Exact rules satisfy FJR+---a fact that is almost immediate from the definitions. We then prove that the recently defined extensions of the above rules are closely related to the FJR-Exact family. In particular, we show that FJR-MES from \citet{frank2026polynomial} is part of the FJR-Exact family and that FJR-GJCR from \citet{frank2026polynomial} and the RBG rule from \citet{teh2026strengthening} are nearly members of the family, differing only in quota used and termination condition, respectively.

We begin by recalling the definition of EJR-Exact. At a high level, the rule gives a voter 1 unit of money, and at each step purchases a candidate using this money, ensuring that no voter's payment is too large. By keeping enough money in reserve for each voter, the algorithm ensures that voters will have enough money to buy the candidates needed to refute an EJR+ objection. 
In particular, at each step the algorithm keeps track of the largest $\ell$ for which the voter is part of an EJR+-deviating group at level $\ell$. The algorithm then leaves each voter enough money such that if an EJR+ violation exists, the voters witnessing it have enough money to buy the candidate witnessing this violation. Thus when the algorithm terminates, it must be that there are no EJR+-deviating groups remaining.

For each candidate we define their EJR+ demand to be the largest $\ell$ for which they are part of a violation and for each voter the EJR+ entitlement as the largest $\ell$ for which they are part of a violation.

\begin{definition}
    The \emph{EJR+ demand} $d^{\EJR}(c,W)$ of a candidate $c\in C\setminus W$ for committee $W$ is the largest level $\ell$ for which there exists an EJR+-deviating group $S$ at level $\ell$ that jointly approves $c$: $c \in \bigcap_{i\in S} A_i$. If there is no level $\ell$ at which $c$ is approved by a deviating group then $d^{\EJR}(c,W) = 0$.
\end{definition}

\begin{definition}
    The \emph{EJR+ entitlement} $\en^{\EJR}(i, W)$ of a voter $i\in N$ for committee $W$ is the largest level $\ell > s_i(W)$ for which there exists an outside candidate $c\in A_i \cap (C\setminus W)$ such that $d^{\EJR}(c,W) = \ell$. If no such $\ell$ exists then $\en^{\EJR}(i,W) = 0$.
\end{definition}

\begin{algorithm}[htbp]
\caption{EJR-Exact}
\label{alg:ejr-exact}
\begin{algorithmic}[1]
    \Require Election $(N,C, \mathcal{A}, k)$
    \State $W \gets \varnothing$
    \State $b_i \gets 1$ for every $i \in N$

    \While{\textbf{True}}
        \State Find any $c \in C \setminus W$ and nonnegative payments
               $(p_{i,c})_{i\in N}$ satisfying
        \Statex \hspace{\algorithmicindent}
            $\begin{aligned}
                \text{1)}\quad
                    & p_{i,c} = 0
                    && \forall i \notin N_c,
                    \\[6pt]
                \text{2)}\quad
                    & b_i - p_{i,c} \geq 
                    \begin{cases}
                        \dfrac{\en^{\EJR}(i, W\cup \{c\}) - s_i(W \cup \{c\})}{\en^{\EJR}(i, W\cup \{c\})}, & \text{if } \en^{\EJR}(i, W\cup \{c\}) > s_i(W \cup \{c\})\\
                        0 & \text{else}
                    \end{cases}
                    && \forall i \in N,
                    \\[6pt]
                \text{3)}\quad
                    & \sum_{i\in N} p_{i,c} = \frac{n}{k}.
            \end{aligned}$

        \If{no such candidate and payments exist}
            \State \textbf{break}
        \EndIf

        \State $W \gets W \cup \{c\}$
        \ForAll{$i \in N_c$}
            \State $b_i \gets b_i - p_{i,c}$
        \EndFor
    \EndWhile
    \State \Return $W$
\end{algorithmic}
\end{algorithm}

\Cref{alg:ejr-exact} defines a family of algorithms, as it only gives a schema for what the algorithms should do. Each algorithm in the family purchases candidates sequentially, with the only requirement being that each time it purchases a candidate the payments towards that candidate satisfy the three required conditions. As with our definition of payment systems, we require that only voters that approve a candidate pay for that candidate. We furthermore require that the total payment received by a candidate is $\frac{n}{k}$. Finally, we ensure that each voter has enough money left after the candidate is purchased (requirement (2)).
The quantity $b_i - p_{i,c}$ is the remaining budget of voter $i$ after $c$ is purchased. We then check what the entitlement of the voter is relative to the committee $W \cup \{c\}$ after $c$ is added. If the entitlement of the voter is greater than their satisfaction, this means that they are part of an EJR+-deviating group at level equal to their entitlement. Recall that by \Cref{lem:ejr+_optimal}, the price system that minimizes the deviation potential of a voter at level $\ell$ sets $\frac{r_i}{\ell - s_i} = \frac{1}{\ell}$. We want to leave each voter with remaining budget greater than or equal to their deviation potential under this price system, so that they can purchase a candidate that witnesses an EJR+ violation.
Thus if the voter is part of a deviation at level $\en^{\EJR}(i, W\cup \{c\})$, we need leave them at least $\frac{\en^{\EJR}(i, W\cup \{c\}) - s_i(W \cup \{c\})}{\en^{\EJR}(i, W\cup \{c\})}$ budget.

To come up with a corresponding FJR-Exact algorithm, we do not need to change much. In fact, the only thing we need to do differently is change the requirement on how much money each voter has remaining in each round. We first need to define an analog of demand and entitlement for FJR+. We begin with a definition of demand based on the fractional deviations definition of FJR+, \Cref{def:fjr+}. We begin with this as the fractional deviations make it clear what is ``the highest level at which a candidate is part of an FJR+ violation".

\begin{definition}
     The \emph{FJR+ demand} $d^{\text{FJR}}(c,W)$ of a candidate $c\in C\setminus W$ for committee $W$ is the largest level $\ell$ for which there exists a fractional deviating group at level $\ell$ with $z_c >0$. If there is no level at which $c$ participates positively in a fractional deviating group then $d^{\FJR}({c,W}) = 0$.
\end{definition}

For the purposes of our proofs it will also be useful to define the FJR+ demand from the perspective of payment systems as well. Using the connection between the two definitions as LP duals of each other we can rewrite the demand as follows.

\begin{lemma}
    Given a committee $W$, candidate $c\in C\setminus W$ has demand $d^{\FJR} = \ell$ if and only if there does not exist a payment system $P$ supporting $W$ satisfying the following properties. 
    \begin{enumerate}
        \item Payments towards candidate in $W$ are capped: $\sum_{i\in N_{c'}} p_{i,c'} \leq \frac{n}{k}, \, \forall c'\in W$.
        \item The deviating power of each outside candidate is capped: $\delta_{c'}(\ell) \leq \frac{n}{k}, \, \forall c'\in C\setminus W$.
        \item The deviating power of $c$ is strictly smaller than the quota: $\delta_c(\ell) < \frac{n}{k}$.
    \end{enumerate}
\end{lemma}

\begin{proof}
    
\end{proof}

 We give some intuition for why this is the right way to think about demand of a candidate from the payment system perspective. 
 For EJR+ it is easy to determine from the payment system which candidates stand as an obstruction at a level $\ell$. \Cref{lem:ejr+_optimal} tells us that is always best to assign payments $p_{i,c} = \frac{1}{\ell}$ for each voter $i$ and the candidates $c\in W\cap A_i$ they approve on the committee. Since the same payment system minimizes the deviating potential of all candidates simultaneously, we know that if the deviating potential for a candidate is greater than or equal to $\frac{n}{k}$ under this payment system, then this candidate definitely is part of an EJR+ violation. 
For FJR+ things are less clear. A violation of FJR+ tells us that there does not exist a payment system where the deviating
potential of all candidates is less than $\frac{n}{k}$. However, this might mean that in some payment systems the deviating potential of a candidate $c_1$ exceeds $\frac{n}{k}$ while in others the deviating potential of a candidate $c_2$ exceeds $\frac{n}{k}$. Thus, unlike in EJR+ where a single candidate always causes a violation, in FJR+ it can be that multiple candidates are required to cause an obstruction, as satisfying their constraints simultaneously is not always possible.

Recall \Cref{ex:bounded-pav-core} where two voters have approval sets $A_1 = \{a,b\}$ and $A_2 = \{a,c\}$ respectively, and the committee is $W = \{a,d,e\}$. In fact, these two voters have an FJR (and thus FJR+) violation for this committee. We argued earlier that in order to capture this violation, we need to impose a payment cap on candidates in the committee, namely $a$. This forces our payment systems to not be wasteful and pay too much money to $a$. Similarly, determining which candidates are critical to a deviation requires not being wasteful with the deviating potentials. Consider the payment system with $p_{1, a} = 0, r_i = 1, p_{2,a} = \frac{1}{2}, r_i = \frac{1}{2}$. This system gives $b$ a deviating potential of $1 > \frac{n}{k} = \frac{2}{3}$, but only gives $c$ a deviating potential of $\frac{1}{2}$. Thus this system makes it appear as though $c$ is not a deviating threat. However, to justify $b$ as part of the deviation it only needs to be paid $\frac{2}{3}$. If we require that the payment system not be wasteful and cap each deviating potential at $\frac{n}{k}$ then the unique payment system satisfying the requirements is $p_{1,a} = \frac{1}{3}, r_1 = \frac{2}{3}, p_{2,a} = \frac{1}{3}, r_2 = \frac{2}{3}$. This then gives both $b$ and $c$ a deviating potential of $\frac{2}{3}$, highlighting them both as critical to the deviation.
Thus, to check whether a candidate is part of a deviation, we check whether there exists a payment system that is not wasteful with payments to candidates on the committee or outside of it. 

Using the definition of demand we can define a corresponding definition of entitlement for FJR+.

\begin{definition}
    Let the FJR+ entitlement of a voter $i$ under a committee $W$ be 
    \[
        en^{\text{FJR}}(i,W) = \max \left( \{0\} \cup \{d^{\text{FJR}}(c,W) \mid c\in A_i \setminus W, d^{\text{FJR}}(c,W) > s_i (W)\}\right)
    \]
\end{definition}    

We are now almost ready to give the definition of FJR-Exact. We must now determine how much money we should leave each voter at the end of each round. 
Recall that because of the payment caps in FJR+, we are not always able to give each voter the uniform price system. It may be that we need to make their payment smaller to satisfy payment cap constraints, meaning that their remaining budget is larger, and thus that their deviation payment is larger than it is in EJR+. So in order to leave voters with enough money remaining to purchase a candidate for whom they are part of an FJR+ violation at level $\ell$, we need to leave them more than $\frac{r_i}{\ell - s_i}$ and more than all of their previous payments. To make sure they always have more remaining than the payment in the algorithm we require that $\frac{r_i}{\ell - s_i} > p_{i,c}$. The amount of budget we require a voter to have remaining becomes
\[
    \frac{b_i}{
                        1 + \max\left(
                            0,
                            \en^{\FJR}(i,W\cup\{c\})
                            - s_i(W\cup\{c\})
                        \right)
                    }
\]

This ensures that after the payment is made, the voter has remaining money $b_i - p_{i,c}$ exceeding their deviation potential. To see why this is the case consider the following lemma.

\begin{algorithm}[htbp]
\caption{FJR-Exact}
\label{alg:fjr-exact}
\begin{algorithmic}[1]
    \Require Election $(N,C, \mathcal{A}, k)$
    \State $W \gets \varnothing$
    \State $b_i \gets 1$ for every $i \in N$

    \While{\textbf{True}}
        \State Find any $c \in C \setminus W$ and nonnegative payments
               $(p_{i,c})_{i\in N}$ satisfying
        \Statex \hspace{\algorithmicindent}
            $\begin{aligned}
                \text{1)}\quad
                    & p_{i,c} = 0
                    && \text{for all } i \notin N_c,
                    \\[6pt]
                \text{2)}\quad
                    & p_{i,c} \le
                    \frac{b_i}{
                        1 + \max\left(
                            0,
                            \en^{\FJR}(i,W\cup\{c\})
                            - s_i(W\cup\{c\})
                        \right)
                    }
                    && \text{for all } i \in N,
                    \\[6pt]
                \text{3)}\quad
                    & \sum_{i\in N} p_{i,c} = \frac{n}{k}.
            \end{aligned}$

        \If{no such candidate and payments exist}
            \State \textbf{break}
        \EndIf

        \State $W \gets W \cup \{c\}$
        \ForAll{$i \in N_c$}
            \State $b_i \gets b_i - p_{i,c}$
        \EndFor
    \EndWhile
    \State \Return $W$
\end{algorithmic}
\end{algorithm}

\begin{lemma}
\label{lem:fjr+_violation_demand}
If a committee $W$ violates FJR+ at level $\ell$ then for every capped payment system $P$ there exists a candidate $c\in C\setminus W$ such that $d^{\text{FJR}}(c,W) \geq \ell$ and $\sum_{S_{\ell} \cap N_c} \max \left(\frac{r_i}{\ell - s_i}, \max_{c' \in W} p_{i,c'}\right) \geq \frac{n}{k}$.
\end{lemma}

\begin{proof}
    We prove the statement by proving the contrapositive. Assume that there exists a capped payment system supporting $W$ such that for each outside candidate $c\in C\setminus W$ with $d^{\text{FJR}}(c,W) \geq \ell$ the payments satisfy $\sum_{S_{\ell} \cap N_c} \max \left(\frac{r_i}{\ell - s_i}, \max_{c' \in W} p_{i,c'}\right) < \frac{n}{k}$.
    
    To complete the proof we will average various payment systems to eventually reach a payment system that certifies $W$ satisfies FJR+ at level $\ell$. Since the deviating potential of a candidate is a max over payments and the scaled remainder, when we take the convex combination of two payment systems, the deviating potential of the resulting system is at most the convex combination of the original deviating potentials. This follows from the convexity of the max function.

    For every outside candidate $c\in C\setminus W$ with $d^{\text{FJR}}(c,W) < \ell$, by the definition of demand there must be a capped payment system $Q_c$ such that the deviating potential of each outside candidate is weakly less than $\frac{n}{k}$ and the deviating potential of $c$ is strictly less than $\frac{n}{k}$. If we average these payment systems together we get a capped payment system $Q$ such that the deviating potential for each outside candidate is weakly less than $\frac{n}{k}$ and the deviating potential of each outside candidate with demand less than $\ell$ is strictly less than $\frac{n}{k}$.
    Finally, we create the payment system $(1-\varepsilon)Q + \varepsilon P$. For sufficiently small $\varepsilon$, by convexity we get a payment system with deviating potential strictly less than $\frac{n}{k}$ for all outside candidates. 
\end{proof}

As a corollary, this tells us that FJR+ being satisfied is equivalent to all remaining candidates having zero demand.

\begin{corollary}
\label{cor:fjr+_demand_characterization}
    A committee $W$ satisfies FJR+ if and only if $|W| \leq k$ and $d^{\text{FJR}}(c,W) = 0$ for all $c\in C\setminus W$. 
\end{corollary}

\begin{proof}
    The forward direction follows since the payment system certifying that $W$ satisfies FJR+ also prevents any candidate from claiming to have demand greater than 0.
    The inverse follows since if $W$ fails FJR+ then it fails at some level $\ell$ and then \Cref{lem:fjr+_violation_demand} implies that there exists a $c\in C\setminus W$ with positive demand.
\end{proof}

For the remainder of our proofs we will need to know that the entitlements and demands are monotonically decreasing, which we show in the following lemma.

\begin{lemma}
    \label{lem:fjr_monotonicity}
    The FJR+ demand of an outside candidate and FJR+ entitlement of a voter are monotonically decreasing as candidates are added to the committee.
\end{lemma}

\begin{proof}
    Assume that a candidate $c\in C\setminus W$ does not have FJR+ demand at level $\ell$. Therefore by the definition of demand there exists a capped payment system $P$ such that each outside candidate has deviating potential weakly less than $\frac{n}{k}$ and $c$ has deviating potential strictly less than $\frac{n}{k}$.
    Say that some candidate $a \in C\setminus W$ is added to the committee. We show how to construct a payment system that certifies $c$ still does not have FJR-demand at level $\ell$.

    For each voter $i\in S_{\ell}\cap N_a$ supporting $a$ and having satisfaction less than $\ell$ before $a$ is added, let $p_{i,a} = \frac{r_i}{\ell - s_i}$ and $r'_i = r_i - p_{i,a}$. Then the payment $a$ receives is in total at most the deviating potential $a$ had under $P$, and thus less than or equal to $\frac{n}{k}$. The deviating potential of each voter who did not pay for $a$ is unchanged. For those voters that paid for $a$ their new deviating potential is $\max (\frac{r'_i}{\ell - s'_i}, \max_{c'\in W} p_{i,c'}, p_{i,a})$. Since $p_{i,a} = \frac{r_i}{\ell - s_i}$ and 
    \[
        \frac{r'_i}{\ell - s'_i} = \frac{r_i - \frac{r_i}{\ell - s_i}}{\ell - s_i - 1} = \frac{\frac{r_i(\ell - s_i - 1)}{\ell - s_i}}{\ell - s_i - 1} = \frac{r}{\ell - s_i},
    \]
    the deviating potential for this voter stays the same as before $a$ was added.
    Thus we constructed a capped payment system for $W \cup \{a\}$ deviating potentials no greater than those in $P$, certifying that $c$ does not have FJR-demand at level $\ell$.

    Since a voter's entitlement is equal to the maximum demand of any candidate they support, and demands are nonincreasing, the entitlement must also be nonincreasing.
\end{proof}

We can now connect the remaining budget of the voter at each round to their maximum payments made previously. This tells us that the deviation potential of each voter is coming from their remaining budget, rather than their maximum payment.

\begin{lemma}
\label{lem:fjr_exact_budget}
    For any FJR-Exact rule, after $j$ candidates have been purchased, the remaining budget of each voter satisfies the inequality
    \[
        b_i \geq (\en^{\FJR}(i, W_j) - s_i(W_j))(\max_{c\in W_j} p_{i,c})
    \]
\end{lemma}

\begin{proof}
    We prove this by induction. For $j=0$ the inequality holds trivially, as the maximum payment is 0. Now assume the inequality holds after $j$ candidates have been purchased. We prove that it holds after $j+1$ candidates have been purchased. Let $c$ be the candidate purchased in round $j+1$, and let $b^{j}_i$ and $b^{j+1}_i$ be voter $i$'s remaining budget before and after $c$ is purchased. For any voter not in $N_c$, their satisfaction stays the same when $c$ is added, and their entitlement does not decrease, per \Cref{lem:fjr_monotonicity}. Thus for these voters $\en^{\FJR}(i, W_j) - s_i(W_j) \geq \en^{\FJR}(i, W_{j+1}) - s_i(W_{j+1})$ and $b^{j+1}_i = b^{j}_i$. Therefore by the induction hypothesis, $b^{j+1}_i \geq (\en^{\FJR}(i, W_{j+1}) - s_i(W_{j+1}))(\max_{c\in W_{j+1}} p_{i,c})$, so the statement holds.

    Next we analyze a voter $i\in N_c$ approving $c$. If the entitlement gap for this voter after $c$ is added is 0, $\en^{\FJR}(i, W_{j+1}) - s_i(W_{j+1}) = 0$, then the statement only requires that $b^{j+1}_i \geq 0$. Since the algorithm requires that $p_{i,c} \leq b^{j}_i$, we have that $b^{j+1}_i = b^{j}_i - p_{i,c} \geq 0$, and the statement holds.
    Otherwise the entitlement gap is strictly positive and the constraint on the payment becomes $p_{i,c} \leq \frac{b^{j}_i}{\en^{\FJR}(i, W_{j+1}) - s_i(W_{j+1}) + 1}$. For these voters, their satisfaction increases by 1 when $c$ is added. Thus by the monotonicity of entitlement from \Cref{lem:fjr_monotonicity}, we have $\en^{\FJR}(i, W_j) - s_i(W_j) \geq \en^{\FJR}(i, W_{j+1}) - s_i(W_{j+1}) + 1$. Then, if $\max_{c'\in W_{j}} p_{i,c'} > 0$ then by the induction hypothesis we have 
    \[
    \max_{c'\in W_{j}} p_{i,c'} \leq \frac{b_i}{\en^{\FJR}(i, W_j) - s_i(W_j)} \leq \frac{b_i}{\en^{\FJR}(i, W_{j+1}) - s_i(W_{j+1}) + 1}.
    \]
    If the voter only had zero payments before $c$ was added, then the payment to $c$ is the new maximum. Either way, using the bounds on the previous and new payments we conclude that that the statement holds.
    \begin{align*}
        b^{j+1}_i = b^{j}_i - p_{i,c} &\geq b^{j}_i - \frac{b^{j}_i}{\en^{\FJR}(i, W_{j+1}) - s_i(W_{j+1}) + 1} \\
        &= (\en^{\FJR}(i, W_{j+1}) - s_i(W_{j+1})) \cdot \frac{b^{j}_i }{\en^{\FJR}(i, W_{j+1}) - s_i(W_{j+1}) + 1}\\
        &\geq (\en^{\FJR}(i, W_{j+1}) - s_i(W_{j+1}))\cdot \max \left(\max_{c'\in W_{j}} p_{i,c'}, p_{i,c}\right)
    \end{align*}
\end{proof}

In fact, using either this constraint or the one in the algorithm description is identical. Indeed the above lemma shows that the payment constraint implies the budget constraint. To see the other direction note that the budget constraint implies that $b^{j}_i - p_{i,c} \geq (\en^{\FJR}(i, W_{j+1}) - s_i(W_{j+1}))\cdot p_{i,c}$ and therefore that $p_{i,c} \leq \frac{b^{j}_i}{1+ \en^{\FJR}(i, W_{j+1}) - s_i(W_{j+1})}$, precisely the requirement on the payment in the algorithm description.

Next we show that the FJR-Exact rule always returns committees that are within the size constraint and give the exact termination condition for the algorithm.

\begin{lemma}
    \label{lem:fjr_exact_termination}
    Every rule in the FJR-Exact family always returns a committee of size at most $k$ and terminates if and only if each unselected candidate $c$ has demand 0 and $\sum_{i\in N_c} b_i < \frac{n}{k}$.
\end{lemma}

\begin{proof}
    Consider any rule in the family. Firstly, a voter's budget can never be negative, since each payment satisfies the requirement $p_{i,c} \leq b_i$. So the voter's collectively spend at most $n$ budget, and purchasing a candidate costs $\frac{n}{k}$, so no more than $k$ candidates are selected by the rule.

    Now, suppose the rule is in iteration $j+1$ and $W_j$ is the current committee. Let $b_i$, $e_i = en^{FJR}(i, W_j)$, and $s_i = s_i(W_j)$ be the remaining budget, entitlement, and satisfaction of voter $i$ at this point. Let $\ell$ be the maximum demand of any outside candidate $c\in C\setminus W_j$.
    First we show that if $\ell > 0$ then the rule can make another purchase. Since a candidate has demand $\ell$, $W_j$ violates FJR+ at level $\ell$. Then by applying \Cref{lem:fjr+_violation_demand} to the historical payment system generated by the algorithm so far, there must be a candidate $c\in C\setminus W_j$ such that $d^{\FJR}(c,W_j) \geq \ell$ and $\sum_{S_{\ell} \cap N_c} \max(\frac{b_i}{\ell - s_i}, \max_{c' \in W_j} p_{i,c'}) \geq \frac{n}{k}$. By \Cref{lem:fjr_exact_budget}, we know that for each of the voters in $S_{\ell} \cap N_c$, their budget satisfies $\frac{b_i}{e_i - s_i} \geq \max_{c' \in W_j} p_{i,c'}$. Since each of these voters approves $c$, and $c$ attains is the maximum demand of any candidate, they each have $e_i = \ell$. After $c$ is added to the committee, their satisfaction increases by exactly 1, and by \Cref{lem:fjr_monotonicity} their entitlement does not increase. Therefore we conclude that
    \[
    \frac{n}{k} \leq \sum_{S_{\ell} \cap N_c} \frac{b_i}{\ell - s_i} \leq \sum_{i \in S_{\ell} \cap N_c} \frac{b_i}{\max(1, \ell - s_i)} \leq   \sum_{i \in S_{\ell} \cap N_c} \frac{b_i}{1 + \max(0, \en^{\FJR}(i, W_j \cup \{c\} - s_i(W_j \cup \{c\})}
    \]
    Since the voters in $S_{\ell} \cap N_c$ are able to make payments to $c$ up to the term in the rightmost sum, this means they can jointly afford to pay for $c$. Thus $c$ can be selected and the algorithm can continue.

    Next we handle the case where $\ell =0$. In this case, the bound on the payments that voters can make to purchase a candidate $c$ they approve of become $p_{i,c} \leq b_i$. Therefore if there exists a candidate $c\in C\setminus W_j$ with $\sum_{i\in N_c} b_i \geq \frac{n}{k}$, the algorithm can purchase that candidate and continue. 

    Finally, if $\ell = 0$ and each outside candidate $c\in C\setminus W_j$ has $\sum_{i\in N_c} b_i < \frac{n}{k}$ then the algorithm must terminate as no valid payments exist that allow for the purchase of another candidate. This proves the if and only if condition on termination.
\end{proof}

As a corollary, since the termination condition tells us that all remaining candidates have demand 0, we know that the rule satisfies FJR+.

\begin{proposition}
    \label{prop:fjr_exact_fjr+}
    Every rule in the FJR-Exact family and any completion of that rule satisfies FJR+.
\end{proposition}

\begin{proof}
    By \Cref{lem:fjr_exact_termination}, when FJR-Exact terminates and returns committee $W$, each outside candidate $c\in C\setminus W$ has demand 0. An additional completion phase may add candidates and yield a final committee $W'$. By \Cref{lem:fjr_monotonicity}, the demand of any candidate will not increase during the completion phase. Therefore, \Cref{cor:fjr+_demand_characterization} tells us that $W$ satisfies FJR+.
\end{proof}

As we noted earlier, the only difference between FJR-Exact an EJR-Exact is the FJR-Exact places a tighter restriction on the payments. We now make this formal.

\begin{proposition}
    The FJR-Exact family is a strict subset of the EJR-Exact family.
\end{proposition}

Intuitively, EJR-Exact requires each voter keeps enough budget to be able to pay for candidates that witness an EJR+ violation, and FJR-Exact does the same for FJR+ violations. Since an EJR+ violation is a type of FJR+ violation, FJR-Exact requires that enough budget is retained to pay for those as well.

\begin{proof}
    We begin by proving that each FJR-Exact rule is also an EJR-Exact rule. The algorithm families are almost exactly the same, save for their 2nd requirement on the payments. Thus we need to show that a payment satisfying the 2nd requirement of FJR-Exact also satisfies the 2nd requirement of EJR-Exact. In particular, when $c$ is added the payments for $c$ must satisfy the EJR-Exact requirement that 
    \[
    b_i - p_{i,c} \geq \frac{\en^{\EJR}(i, W\cup \{c\}) - s_i (W\cup \{c\})}{\en^{\EJR}(i, W\cup \{c\})}.
    \]
    Say that $c$ is the $j$th candidate added to the committee. Let $b_i$ and $W_j$ be the remaining budget of $i$ and the committee after $c$ is added, respectively. Then the EJR-Exact requirement can be equivalently stated as
    \[
        b_i \geq \frac{\en^{\EJR}(i,W_j) - s_i(W_j)}{\en^{\EJR}(i,W_j)}.
    \]
    We prove that the remaining budget generated by FJR-Exact after $j$ candidates are added satisfies this inequality. Let $M_i = \max_{c\in W} p_{i,c}$ be the maximum payment that $i$ made. Then since each voter's payments and remaining budget sum to 1, we have $s_i(W_j) M_i + b_i \geq 1$. Furthermore, \Cref{lem:fjr_exact_budget} tells us that $M_i \leq \frac{b_i}{\en^{\FJR}(i,W_j) - s_i(W_j)}$. Combining these inequalities we get
    \[
    1 \leq b_i + s_i(W_j) M_i \leq b_i + \frac{s_i(W_j) b_i}{\en^{\FJR}(i,W_j) - s_i(W_j)} = \frac{\en^{\FJR}(i,W_j) b_i}{\en^{\FJR}(i,W_j) - s_i(W_j)}.
    \]
    Rearranging terms this simplifies to $b_i \geq \frac{\en^{\FJR}(i,W_j) - s_i(W_j)}{\en^{\FJR}(i,W_j) b_i}$. This is almost the desired equation, except it uses FJR+ entitlement instead of EJR+ entitlement. But we note that $d^{FJR}(c,W) \geq d^{EJR}(c,W)$ and therefore the $\en^{\FJR}(i, W_j) \geq \en^{\EJR}(i, W_j)$. 
    % TODO Brief sentence explaining this. Not sure if defining demand wrt payment systems or violations.
    Indeed, capped payment systems are a type of payment system. So if a candidate has EJR+ demand of $\ell$, there is no payment system certifying it at level $\ell$ and therefore no capped payment system certifying it at level $\ell$. Thus it also has FJR+ demand of $\ell$.
    Therefore we get
    \[
    b_i \geq \frac{\en^{\FJR}(i,W_j) - s_i(W_j)}{\en^{\FJR}(i,W_j)} = 1 - \frac{s_i(W_j)}{\en^{\FJR}(i,W_j)} \geq 1 - \frac{s_i(W_j)}{\en^{\EJR}(i,W_j)} = \frac{\en^{\EJR}(i,W_j) - s_i(W_j)}{\en^{\EJR}(i,W_j)}.
    \]
    Thus we conclude that the remaining budget after each iteration of FJR-Exact satisfies the requirement of EJR-Exact. 

    Finally, we need to show that FJR-Exact does not terminate before EJR-Exact does. By \Cref{lem:fjr_exact_termination}, the algorithm terminates only when each unselected candidate $c$ has $\sum_{i\in N_c} b_i < \frac{n}{k}$. In such a state, EJR-Exact must terminate too as no candidate can be purchased with payments satisfying the 3rd condition. Therefore, if EJR-Exact purchases a candidate, then FJR-Exact also purchases a candidate. Thus we conclude that each FJR-Exact rule is also an EJR-Exact rule.

    To show strictness, note that MES is in the EJR-Exact family, yet it does not satisfy FJR~\citep{sanchez2025note,peters2021proportional}.
\end{proof}

\subsubsection{Connections to Prior Algorithms}
We begin by considering the FJR-MES algorithm of \citet{frank2026polynomial}. We give the definition of the algorithm and then show that it is part of the FJR-Exact family.

\begin{definition}[FJR-MES~\cite{frank2026polynomial}]
    Each voter starts with a budget $b_i = 1$. We overload the meaning of $s_i$ to denote that satisfaction a voter has for a committee at each step. In each iteration the rule finds the outside candidate $c\in C\setminus W$ with the smallest $\rho_c > 0$ satisfying the equation $\sum_{i\in N_c} \frac{b_i}{\max (1, 1/\rho_c- s_i)} = \frac{n}{k}$. If no such candidate exists, the rule stops. Otherwise $c$ is added to the committee, and for each voter $i\in N_c$, we remove $\frac{b_i}{\max (1, 1/\rho_c- s_i)}$ from their remaining budget.
\end{definition}

The proof follows the same structure as the proof by \citet{sanchez2025note} that MES is a member of the EJR-Exact family.
\begin{proposition}
    FJR-MES is a member of the FJR-Exact family.
\end{proposition}

\begin{proof}
    We prove by induction that each times FJR-MES purchases a candidate, the payments satisfy the requirements of FJR-Exact. Since the rule requires that only approvers pay for a candidate and a total of $\frac{n}{k}$ budget is collected, the first and third conditions from FJR-Exact are always satisfied. Thus it remains only to prove the payments satisfy the second condition. We use induction on the number of candidates $j$ added to the committee.
    When $j=0$ no candidates have been added yet, and each voter is given a budget of 1, exactly matching the requirement of FJR-Exact.

    Now assume that the payments made by FJR-MES in purchasing the first $j$ candidates satisfy the requirements of FJR-Exact. We prove that the the payment for candidate $j+1$ also satisfy the requirements. Let $W_j$ and $(b_i)_{i\in N}$ be the committee and remaining budgets after $j$ candidates are purchased. Let $\ell$ be the maximum demand of any candidate in $C\setminus W_j$. If $\ell = 0$ then all candidates have demand 0, all voters have entitlement 0, and the second requirement on the payments becomes $p_{i,c} \leq b_i$, which is satisfied by FJR-MES.

    Otherwise, we know that $\ell \geq 1$. Then by applying \Cref{lem:fjr+_violation_demand} to the payment system generated by the rule so far, there exists a candidate $c\in C\setminus W$ with demand $\ell$ and $\sum_{S_{\ell} \cap N_c} \max \left( \frac{b_i}{\ell - s_i(W_j)}, \max_{c' \in W_j p_{i,c'}} \right) \geq \frac{n}{k}$. Each voter in $S_{\ell \cap N_c}$ has entitlement exactly $\ell$ since they approve $c$ and $\ell$ is the maximum demand. Furthermore, by the induction hypothesis the payments satisfied the requirements of FJR-Exact in the first $j$ rounds, so by \Cref{lem:fjr_exact_budget}, for each voter in $S_{\ell} \cap N_c$ we have
    \[
        \frac{b_i}{\ell - s_i(W_j)} = \frac{b_i}{\en^{FJR}(i, W_j) - s_i(W_j)} \geq \max_{c' \in W_j} p_{i,c'},
    \]
    where the first inequality follows since $\ell$ is the maximum demand and therefore $\en^{\FJR}(i,W_j) \leq \ell$. Putting these together, it must by that $\sum_{S_{\ell} \cap N_c} \frac{b_i}{\ell - s_i(W_j)} \geq \frac{n}{k}$. In words, candidate $c$ can be purchased by FJR-MES with each of its approvers paying at most $\frac{b_i}{\ell - s_i(W_j)}$. Translating this to the payment formulation $\frac{b_i}{1/\rho_c - s_i(W_j)}$ used by FJR-MES, we get that $\rho_c \leq \frac{1}{\ell}$.

    Let $c^*$ be the candidate selected by FJR-MES in this round. Now we prove that the payments made by FJR-MES to $c^*$ satisfy the second requirement of FJR-Exact. Since the algorithm selects the candidate with the smallest $\rho$, we know $\rho_{c^*} \leq \rho_c \leq \frac{1}{\ell}$. Let $W_{j+1} = W_j \cup \{c^*\}$ be the committee after $c^*$ is added. By \Cref{lem:fjr_monotonicity}, entitlement does not increase, so for each voter $\en^{\FJR}(i, W_{j+1}) \leq \en^{\FJR}(i, W_{j}) \leq \ell \leq \frac{1}{\rho_{c^*}}$. Furthermore, for each each voter $i\in N_{c^*}$, their satisfaction increases by exactly 1: $s_i(W_{j+1}) = s_i(W_{j}) + 1$. Putting these together, we see that
    \begin{align*}
        p_{i,c^*} 
        & = \frac{b_i}{\max(1, 1/\rho_{c^*} - s_i(W_j))}\\
        &\leq \frac{b_i}{\max(1, \en^{\FJR}(i, W_{j+1}) - s_i(W_{j+1}) + 1)}\\
        &\leq \frac{b_i}{1 + \max(0, \en^{\FJR}(i, W_{j+1}) - s_i(W_{j+1}))}
    \end{align*}

    Therefore the payments made by FJR-MES satisfy the requirements of FJR-Exact. It remains only to show that the algorithms terminate at the same time. FJR-MES terminates exactly when no candidates can be afforded at any $\rho_{c^*}$. In particular when $\sum_{i\in N_c} b_i < \frac{n}{k}$ for all outside candidates $c\in C\setminus W$. By \Cref{lem:fjr_exact_termination} this is exactly when FJR-Exact terminates. Thus, we conclude the FJR-MES is part of the FJR-Exact family.
\end{proof}

Next we consider the RBG rule of \citet{teh2026strengthening}. We show that it is very closely related to FJR-Exact. In particular, it satisfies the payment constraints of FJR-Exact at each iteration, but may terminate earlier.

\begin{lemma}
\label{lem:rbg_remaining_budget}
    After RBG adds a candidate at a level $\ell$, the budgets and payments of each voter $i$ satisfy the inequality $b_i \geq (\ell - s_i(W)) \max_{c\in W} p_{i,c}$.
\end{lemma}

\begin{proof}
    We prove this by induction on the number of candidates added to the committee. When $0$ candidates have been added, the inequality holds as the maximum payment thus far is 0. Assume that the statement holds after $j$ candidates have been added to the committee. We prove it holds after $j+1$ have been added. Let $(b_i^j)_{i\in N}$ and $W_j$ be the remaining budgets and committee after $j$ candidates are added, and $\ell$ be the level that the $j$th candidate was added at. Then by the induction hypothesis $b_i^j \geq (\ell - s_i(W_j)) \max_{c\in W_j} p_{i,c}$. Now consider that a candidate $c$ is added to the committee in round $j+1$ at a level $\ell'$. Let $W_{j+1} = W_j \cup\{c\}$ be the committee after $c$ was added and $(b_i^{j+1})_{i\in N}$ be the remaining budgets of the voters. Then the only voters that paid for $c$ were those in $S_{\ell'} \cap N_c$. Their satisfaction increased by exactly 1 and their payments were bounded: $p_{i,c} \leq \frac{b_i^j}{\ell' - s_i(W_j)}$. Using this bound and the induction hypothesis, we bound each voter's new budget:
    \[
        b_i^{j+1} = b_i^j - p_{i,c} \geq b_i^j - \frac{b_i^j}{\ell' - s_i(W_j)} \geq \frac{b_i}{\ell'- s_i(W_j)} \cdot \ell' - s_i(W_j) - 1 \geq (\ell' - s_i(W_{j+1})) (\max_{c'\in W_{j+1}} p_{i,c'}).
    \]
    Therefore the budget satisfies the desired bound, and the lemma holds.
\end{proof}

\begin{proposition}
\label{prop:rbg_fjr_exact}
    Each rule in the RBG family of rules adds candidates sequentially in a way that satisfies FJR-Exact. The rule terminates when each outside candidate $c\in C\setminus W$ has demand 0, $d(c,W) = 0$.
\end{proposition}

\begin{proof}
    It is clear that RBG behaves similarly to FJR-Exact, paying for candidates in each round. In fact, the requirements on the payments for RBG already satisfy the first and third requirements on the payments in FJR-Exact. Therefore we only need to prove that the payments satisfy the second requirement of FJR-Exact.

    We will first prove that if RBG is at level $\ell$, then the maximum demand of any candidate is at most $\ell$. For each level $L > \ell$, consider the round $t$ after which no further candidates could be purchased by RBG at level $L$. Let $b^t_i$ and $W_t$ be the remaining budget of voter $i$ and the committee after $t$ candidates were purchased. Since no candidate could be purchased in round $t+1$ at level $L$, it must have been that for each outside candidate $c\in C\setminus W$, $\sum_{i \in S_{L}\cap N_c} \frac{b^t_i}{L - s_i(W_t)} < \frac{n}{k}$. Furthermore, by \Cref{lem:rbg_remaining_budget} we have $b^t_i \geq (L - s_i(W_t)) \max_{c'\in W_t} p_{i,c'}$ for each voter with $s_i(W_t) < L$. Therefore we can bound the deviation power of the outside candidate $c$ at level $L$,
    \[
        \sum_{i\in S_{L} \cap N_c} \max \left(\frac{b^t_i}{L - s_i(W_t)}, \max_{c' \in W} p_{i,c'}\right) \leq \sum_{i\in S_{L} \cap N_c} \frac{b^t_i}{L - s_i(W_t)} < \frac{n}{k}.
    \]
    Therefore, we see that the payment system generated by the rule through the selection of the first $t$ candidates certifies that $W_t$ satisfies FJR+ at level $L$. By definition, this means no candidate has a demand of $L$. By \Cref{lem:fjr_monotonicity}, the demand of a candidate is monotonically decreasing. Thus, for the remainder of iterations in the RBG rule, all candidates will have demand less than $L$. In particular, this means that if the rule is at a level $\ell$ in the current iteration, all candidates have demand at most $\ell$.

    Finally, we use this fact to finish the proof. Since the demand of all candidates is at most $\ell$, the entitlement of all voters is at most $\ell$. Say that the current committee is $W$, and the rule adds a candidate $c$ to the committee at level $\ell$, yielding committee $W' = W\cup \{c\}$. Then we know the only voters that paid for $c$ were those in $S_{\ell} \cap N_c$, meaning they had $s_i(W) < \ell$, and their satisfaction increased by 1 when $c$ was added. Therefore $\ell - s_i(W) \geq \max(0, \en^{\FJR}(i,W) - s_i(W')) + 1$. Putting this together with the monotonicity of entitlement, we bound each voter's payment to $c$,
    \[
        p_{i,c} \leq \frac{b_i}{\ell - s_i(W)} \leq \frac{b_i}{1 + \max(0, \en^{\FJR}(i,W) - s_i(W'))}.
    \]
    This is exactly the second requirement on the payments in FJR-Exact, so we see that each iteration of RBG is an iteration of FJR-Exact.

    RBG may terminate before FJR-Exact does, but when RBG terminates we know that all candidates will have demand 0. This follows from what we proved earlier in the proof. Once no more candidates can be purchased at level 1, all candidates must have demand less than 1, and therefore 0.
\end{proof}

% Maybe save the below note for an extended work on FJR-Exact
% We note that unlike GJCR which always selects a candidate that has the maximum demand, RBG (and FJR-GJCR) may not select a candidate with maximum demand. 
% A true analog of GJCR would select a candidate with maximum FJR+ demand at each round.

Finally, we note that the FJR-GJCR rule of \citet{frank2026polynomial} is almost a member of the RBG family, and thus the FJR-Exact family. In particular, their rule follows the same procedure as RBG, and sets the payment $p_i(c)$ for a voter to be exactly $\frac{b_i}{\ell - s_i(W_j)}$ scaled down such that the sum of payments for $c$ is exactly $\frac{n}{k}$. However, to avoid payments that contain a superpolynomial number of bits and thus lead to a non-polynomial running time, they round each payment down to the nearest multiple of $\frac{1}{k(k+1)}$. As a result, the total payment received by a candidate may be less than $\frac{n}{k}$, but will nevertheless be strictly greater than $\frac{n}{k+1}$. As a result, the number of candidates elected by the rule is still at most $k$. We could define FJR-Exact in a more general way, requiring candidates to receive total payment in the range $(\frac{n}{k+1}, \frac{n}{k})$. Each of these rules would still satisfy FJR+, since leaving voters with more money in each round only strengthens their ability to purchase candidates. Furthermore, such rules will still only elect at most $k$ candidates. FJR-GJCR would then be part of this broader family of rules. Also part of this broader family would be the Droop quota variants of RBG, FJR-GJCR, and FJR-MES. 
%In fact, each FJR-Exact rule that caps the total payment for each candidate to be at most the Droop quota, $\lfloor \frac{n}{k+1}\rfloor + 1$, would satisfy Droop-FJR+, by the same proof as \Cref{prop:fjr_exact_fjr+}.
 
\section{Conclusion}
In this paper we introduced a framework for understanding a number of recent results in multiwinner approval voting. We began by providing an alternative, normatively justified definition of EJR+ and then showed that adding additional requirements in a modular fashion recovers the definitions of other fairness axioms. We showed how under this framework, the harmonic entropy rule and FJR-Exact emerge as natural extensions of PAV and EJR-Exact, respectively. 
Future work should explore other modular ways of constructing axioms. One interesting direction is adding the requirement of a single payment system for EJR+/FJR+, to reflect the meaning of payments as a record of purchase for a committee. Also interesting would be adding to FJR the requirement that candidates in the committee receive exactly $\frac{n}{k}$ in payment, rather than at most $\frac{n}{k}$. This merges the requirements of FJR+ with that of a different fairness axiom---priceability. In fact, adding this requirement to Core+ yields the already studied stable priceability axiom.

Finally, we demonstrated conditions for equivalence for the axioms that differ only in whether they have payment caps or not. This allowed us to recover the connections between Bounded PAV Improvement and Core, and EJR+ and FJR from \cite{golz2026approval}. It would be interesting to study under what conditions we get equivalence for axioms differing only in whether they have homogeneous or heterogeneous satisfaction levels. Doing so would yield connections between FJR+ and Core+, and EJR+ and Bounded PAV Improvement. This would complete the picture for how these axioms relate to one another.

\section*{Acknowledgments}
I thank Edith Elkind for her comments and feedback during the preparation of this paper, and Jeremy Vollen for a useful discussion about FJR+. Various GPT models (chiefly 5.6 Sol and 6 Astra) were used throughout this project as research assistants for rapidly exploring ideas, generating and simplifying proofs and counterexamples, and understanding the harmonic entropy rule. The payment system interpretation of EJR+ and PAV was my own and was the starting point for this work. No AI was used in writing the text, aside from help in formatting pseudocode and tikz.

% TODO:
% - Payment not price
% - Consistent capitalization of Core
% - FJR-Exact vs Exact-FJR
% - Start all definitions and lemmas with Consider an election?
% - Change some lemmas to propositions?
% - Deviation vs violation
% - Deviation payments vs deviation potential vs deviating
% - Check for terminology that is used before it is intorduced or never introduced
% - Add a graphic connecting the axioms
% - Hyphens in definitons, e.g. EJR+-deviating
\bibliography{refs}

\end{document}